\documentclass[10pt]{article} 
\usepackage{latexsym,amsmath,amssymb}
\usepackage{lscape,enumitem}
\usepackage[noend]{algpseudocode}
\usepackage{epstopdf,caption,subcaption,graphicx,xcolor,algorithm,algorithmicx}
\usepackage{tikz,pgfgantt,pgfplots,needspace}
\usepackage{hyperref}
\usepackage[capitalise,noabbrev]{cleveref}
\usetikzlibrary{arrows.meta,positioning,fit,backgrounds,calc}
\usetikzlibrary{shapes,arrows,fit,calc,positioning}
\usetikzlibrary{decorations.pathreplacing}
\normalsize
\newtheorem{theorem}{Theorem}
\newtheorem{lemma}{Lemma}
\newtheorem{corollary}{Corollary}
\newtheorem{proposition}{Proposition}

\newtheorem{observation}{Observation}

\newtheorem{definition}{Definition}

\newenvironment{proof}{{\sc Proof. }}{\hfill$\Box$\vspace{0.1in}}
\def\mcC{\mathcal{C}}
\def\mcH{\mathcal{H}}
\def\mcP{\mathcal{P}}
\def\mcQ{\mathcal{Q}}
\def\mcX{\mathcal{X}}
\title{Approximation algorithms for social welfare maximization in fractional hedonic games}
\author{
Jiaxuan~Ma\thanks{School of Mathematics, Hangzhou Dianzi University. Hangzhou, China.
	Emails: \texttt{\{221070019, 2341070105, chenyong, anzhang\} @hdu.edu.cn};
	ORCIDs: \texttt{0009-0006-4819-4002, 0009-0009-5791-398X, 0000-0001-8982-7757, 0000-0002-2622-5158}}
\and
Mengyuan~Hu$^*$
\and
Yong~Chen$^*$\thanks{Corresponding authors.}
\and
Guohui~Lin\thanks{Department of Computing Science, University of Alberta.  Edmonton, Canada.
	Email: \texttt{guohui@ualberta.ca};
	ORCID: \texttt{0000-0003-4283-3396}} $^{\,\dagger}$
\and
An~Zhang$^*$
}
\date{}
\begin{document}
\maketitle

\begin{abstract}
We study social welfare maximization in fractional hedonic games (FHGs) with symmetric and simple valuations.
Three common social welfare measures have been considered in the literature: utilitarian, egalitarian, and Nash.
While utilitarian social welfare maximization has been studied extensively,
the approximability of egalitarian and Nash social welfare maximization on general graphs remains less understood.
We present a $2$-approximation algorithm for maximizing egalitarian social welfare, improving the previous approximation ratio of $3$,
and, to the best of our knowledge, the first $2$-approximation algorithm for maximizing Nash social welfare.
Both approximation ratios are asymptotically tight for the respective algorithms.
Our central algorithmic technique is a sequential star construction strategy.
Starting from a maximum matching, we greedily augment the current collection of stars in successive stages, increasing the maximum allowed number of satellites by one at each stage.
To complement these algorithmic results,
we establish that it is NP-hard to approximate maximum egalitarian social welfare within any constant factor smaller than $4/3$ on graphs of maximum degree 4 and
that Nash social welfare maximization is APX-hard on graphs of maximum degree $5$.
Finally, we present a polynomial-time exact algorithm for egalitarian social welfare maximization on subcubic graphs.

\end{abstract}

\section*{Acknowledgments}
This research is supported by the NNSF of China (Grant Nos. 12471301, 12371316, 92567201), 
the PNSF of Zhejiang China (Grant No. LZ25A010001),
the China Scholarship Council (Grant Nos. 202508330173, 202508330175), and
the NSERC of Canada.

\newpage
\section{Introduction}
{\em Hedonic games} provide a framework for coalition formation,
in which an agent's preferences over coalition structures are determined by the coalition to which they belong~\cite{ABH14,BJ02}.
Since there are exponentially many candidate coalitions for each agent, an important issue is to obtain succinct representations of such preferences.
A prominent approach to achieving this goal derives an agent's preferences over coalitions from their preferences over the other individual agents~\cite{ABH14}.

{\em Fractional} hedonic games (FHGs), introduced by Aziz et al.~\cite{ABH14}, implement this approach by assigning a numerical valuation for each agent towards every other agent
(and a self-valuation of zero).
Afterwards, an agent's {\em utility} for a coalition is defined as the sum of their valuations towards all members of the coalition divided by the size of the coalition.
Mathematically, an FHG can be represented by an arc-weighted directed graph,
where each vertex represents an agent and the weight of the arc from agent $i$ to agent $j$ represents $i$'s valuation towards $j$.
In this paper, we study FHGs with {\em symmetric} and {\em simple} valuations.
Symmetry means that any two agents $i$ and $j$ have the same valuation towards each other;
simplicity means that each valuation is binary, restricted to the set $\{0, 1\}$.
This setting can therefore be represented by an undirected edge-unweighted graph $G = (V, E)$, where two agents are adjacent if and only if each values the other at $1$.
For a coalition $S \subseteq V$ and an agent $v \in S$, $v$'s utility for $S$ is $\mu_S(v) = \frac {|N_G(v) \cap S|}{|S|} = \frac {\deg_{G[S]}(v)}{|S|}$,
where $N_G(v)$ denotes the neighborhood of $v$ in $G$, $G[S]$ denotes the subgraph of $G$ induced on $S$,
and $\deg_{G[S]}(v)$ is the degree (the number of neighbors) of $v$ in the induced subgraph $G[S]$.
A {\em coalition structure} is a partition of the agents into (any number of) disjoint non-empty coalitions.
Below we use coalition structure and partition interchangeably.

Research on FHGs has examined stability, strategic behavior, popularity, and dynamics of the coalition structures~\cite{BFF18,BBS15,BBW21,BG25,FMM25,FKM21,ZB26}.
In more detail, these studies investigate whether agents can benefit from changing their coalitions or from mis-reporting their valuations towards the others,
how the partitions compare to each other, and whether successive coalition changes lead to stable structures.
While such studies focus on individual agents' preferences and behavior, a social planner asks how to form coalitions that maximize the collective {\em social welfare}.
The common welfare objectives include {\em utilitarian} welfare, which sums the agents' utilities;
{\em egalitarian} welfare, which takes their minimum; 
and {\em Nash} welfare, which takes their geometric mean.
Social welfare in FHGs has been studied from two perspectives.
Studies on the {\em price of anarchy} and {\em price of stability} examine how much welfare can be lost due to stability requirements.
A coalition structure is {\em Nash-stable} if no individual agent wants to unilaterally leave their current coalition to join a different coalition or form a new one.
Other related notions of stability include individual stability, strong Nash-stability, contractual Nash-stability, and core stability, and have received much study.
For example, under utilitarian welfare, Bil\`o et al.~\cite{BFF15,BFF18} studied the price of anarchy and price of stability for Nash-stable coalition structures,
while Carosi et al.~\cite{CMM19} studied these measures for local core stability.
Monaco et al. considered modified FHGs, in which the utility denominator is the coalition size minus one (that is, excluding the agent themselves).
They analyzed these prices for Nash-stable, strong Nash-stable, and core-stable coalition structures under utilitarian~\cite{MMV18} and egalitarian~\cite{MMV19} welfare.

\subsection{Related work}
Algorithmic research asks how closely the optimal welfare can be approximated within polynomial time, as these welfare maximization problems are all NP-hard.

Aziz et al.~\cite{AGG15} studied the computational complexity and approximation algorithms for welfare maximization in FHGs.
It is worth pointing out that before FHGs were introduced by Aziz et al.~\cite{ABH14},
Darlay et al.~\cite{DBM12} examined the {\em maximum dense graph partition} problem, which is equivalent to utilitarian welfare maximization in symmetric and simple FHGs,
and they proved the NP-hardness on general graphs and gave a polynomial-time exact algorithm for trees.
Aziz et al.~\cite{AGG15} subsequently studied all three welfare objectives for FHGs and proved that all three maximization problems are NP-hard even in the symmetric and simple setting.
They presented a maximum-matching based $2$-approximation for utilitarian welfare and a $3$-approximation for egalitarian welfare in symmetric and simple FHGs.
For symmetric weighted (i.e., not simple) FHGs, the authors showed that a maximum-weight matching gives a $4$-approximation for utilitarian welfare;
a subsequent refined analysis by Flammini et al.~\cite{FKM21} proves it to be a $2$-approximation.
Aziz et al.~\cite{AGG15} left open whether an approximation guarantee could be obtained for Nash welfare and
whether the approximation ratios for utilitarian and egalitarian welfare could be improved.

The follow-up research has focused mainly on utilitarian welfare~\cite{BCC25,FKM21}, while the egalitarian and Nash objectives remain relatively under-explored.
These works have considered restricted graph classes, bounds on the number of coalitions, and online settings.
For instance, Bazgan et al.~\cite{BCC25} investigated FHGs on sparse and dense graph classes,
obtaining approximation algorithms for bounded-degree graphs and an {\em efficient polynomial-time approximation scheme} (EPTAS) for sufficiently dense graphs.
Hanaka et al.~\cite{HIO25} designed polynomial-time exact algorithms for utilitarian and egalitarian welfare maximization on unweighted graphs of bounded treewidth.
Li~\cite{Li21} studied utilitarian welfare maximization with an upper bounded number of coalitions.
More recently, Bullinger et al.~\cite{BRS26} examined utilitarian welfare maximization in online FHGs and proposed matching-based algorithms with proven competitive ratios.

Note that a partition maximizing utilitarian welfare may give some agent zero utility, resulting in zero egalitarian and Nash welfare.
This motivates the direct study of egalitarian and Nash welfare maximization;
nevertheless, their approximability on general graphs remains less understood.
In this paper, we design approximation algorithms with proven ratios and prove the inapproximability for these two objectives in general, symmetric and simple FHGs.

\subsection{Contributions and organization}
We study egalitarian and Nash social welfare maximization in symmetric and simple FHGs.
The two problems are denoted as {\sc min-FHG} and {\sc Nash-FHG}, respectively.
We aim to provide both upper bounds and lower bounds on the approximability of the problems.

For {\sc min-FHG}, Aziz et al.~\cite{AGG15} proposed a $3$-approximation algorithm;
we present an improved $2$-approximation algorithm.
For {\sc Nash-FHG}, to the best of our knowledge there is no existing approximation algorithm with a proven ratio,
and we contribute the first $2$-approximation algorithm.
Our central algorithmic technique is a sequential star construction strategy.
Starting from a maximum matching, we greedily augment the current collection of stars in successive stages, increasing the maximum allowed number of satellites by one at each stage.
To complement these algorithmic results, we establish that {\sc min-FHG} on graphs of maximum degree $4$ cannot be approximated within any constant factor smaller than $\frac 43$,
unless P $=$ NP, and that {\sc Nash-FHG} is APX-hard on graphs of maximum degree $5$, with an explicit inapproximability bound of $1.000371$.
Lastly, we provide a polynomial-time exact algorithm for {\sc min-FHG} on subcubic graphs.
Together with the NP-hardness result for graphs of maximum degree $4$, this last algorithmic result establishes a sharp degree boundary for the tractability of {\sc min-FHG}.

The remainder of the paper is organized as follows.
We first introduce graph notation to be used throughout the paper,
and formally define the symmetric and simple FHG model and the social welfare objectives under study in the next section.
Section~3 presents a core algorithm that constructs a partition containing a number of parts equal to the size of a maximum matching.
Sections~4 and~5 are devoted to the two approximation algorithms for {\sc min-FHG} and {\sc Nash-FHG}, respectively, both based on the core algorithm, and their performance analyses.
Section~6 establishes the inapproximability results for min-FHG and Nash-FHG.
Section~7 presents a polynomial-time exact algorithm for min-FHG on subcubic graphs, using an extension of the packing algorithm of Hell and Kirkpatrick proved in Appendix A.
We conclude in Section~8 with a discussion of open problems and future research directions.

\section{Preliminaries}
We fix a simple connected graph $G = (V, E)$ for discussion, where $V$ is the set of vertices and $E$ is the set of edges.
The number $n = |V|$ is referred to as the order of the graph $G$.
If $uv \in E$, then $u$ and $v$ are adjacent in $G$, and they are neighbors of each other.
For any vertex $v \in V$, $N_G(v) = \{u \in V \mid uv \in E\}$ is the set of its neighbors, called the neighborhood of $v$ in $G$.
We use $\deg_G(v) = |N_G(v)|$ to denote the degree of $v \in V$ in $G$, and the maximum degree of (the vertices of) $G$ is denoted as $\Delta(G) = \max_{v \in V} \deg_G(v)$.
Note that when there is no ambiguity, $G$ is dropped from all these notations.
If every vertex has degree $r$ in $G$, then $G$ is $r$-regular.
A $3$-regular graph is also called {\em cubic}.
A graph of maximum degree $\Delta \le 3$ is {\em sub-cubic}.

For a subset $P \subseteq V$ of vertices, we use $E(P)$ to denote the subset of edges of $G$ each connecting two vertices in $P$.
The subgraph of $G$ induced by $P$ is $G[P] = (P, E(P))$.
When $P$ is a part (i.e., coalition) in a partition for the unconstrained {\sc FHG}, we use $E(P)$ to evaluate the utility of a vertex in $P$ (see Definition~\ref{def01}).
We remark that sometimes we impose structural constraints on $P$, such that $E(P)$ must contain some specific subset of edges in order for $P$ to become a candidate coalition,
and this specific subset of edges is used to evaluate the utility of a vertex in $P$.

Given a positive integer $i$, an $i$-clique denoted as $K_i$ is the complete graph on $i$ vertices, i.e., these $i$ vertices are pairwise adjacent.
An $i$-star denoted as $S_i$ is the complete bipartite graph with one vertex on one side and $i$ vertices on the other side.
We note that a $1$-star is exactly a $2$-clique.
A $3$-clique is also called a {\em triangle}.
The graph obtained from a $4$-clique by deleting an edge is called a {\em diamond}.
In an $i$-star where $i \ge 2$, the vertex of degree $i$ is the {\em center} and the others are the {\em satellites}.
An $i$-clique/-star is referred to as a $k^+$-clique/-star when $i \ge k$, and as an $\ell^-$-clique/-star when $i \le \ell$.

\subsection{Fractional hedonic games (FHGs)}
The vertices in the given graph $G = (V, E)$ represent agents, and we use agent and vertex interchangeably.
For a partition $\mcP = \{P_1, P_2, \ldots, P_k\}$ of the vertices, the parts are also called coalitions and they satisfy $P_i \ne \emptyset$ for any $i$,
$P_i \cap P_j = \emptyset$ for any $i \ne j$, and $\bigcup_{i=1}^k P_i = V$.
We use partition and coalition structure interchangeably.

\begin{definition}[Social welfare]
\label{def01}
Given $G = (V, E)$,
\begin{itemize}
\parskip=0pt
\item
	for a non-empty subset $P \subseteq V$, the utility of an agent $v \in P$ is defined as its average valuation of all agents in $P$, including itself, with a self-valuation of zero.
	In the symmetric and simple setting, this utility is $\mu(v) = \frac {\deg_{G[P]}(v)}{|P|}$.
\item
	For a partition $\mcP = \{P_1, P_2, \ldots, P_k\}$ on $G$, its social welfare is a function on the utilities of all the agents;
	in particular,
	\begin{itemize}
	\item
		the utilitarian social welfare is $USW(\mcP) = \sum_{v \in V} \mu(v)$,
	\item
		the egalitarian social welfare is $ESW(\mcP) = \min_{v \in V} \mu(v)$, and
	\item
		the Nash social welfare is $NSW(\mcP) = \prod_{v \in V} \mu(v)^{\frac 1{|V|}}$.
	\end{itemize}
\end{itemize}
\end{definition}

Suppose $P$ is a part of a partition $\mcP$.
One observes that if $G[P]$ is not connected, then since there is no restriction on the number of parts in feasible partitions,
$P$ can be replaced by the collection of the vertex subsets of the connected components in $G[P]$ so that the resultant {\em refined} partition has the equal or greater social welfare.
Therefore, in the sequel we assume without loss of generality that the subgraph induced by every part of any feasible partition is connected.
(For the same reason we assume $G$ is connected.)

\begin{definition}[Problem {\sc FHG} and variants]
\label{def02}
Given $G = (V, E)$, the problem {\sc FHG} is to find a partition $\mcP$ to maximize the USW, or the ESW, or the NSW,
denoted as {\sc sum-FHG}, {\sc min-FHG}, and {\sc Nash-FHG}, respectively.
Furthermore,
\begin{itemize}
\parskip=0pt
\item
	if the induced subgraph on every part of a partition is constrained to contain a spanning subgraph isomorphic to an element of a given collection $\mcX$ of graphs,
	then the problem is denoted as {\sc FHG-$\mcX$};
	for example, {\sc FHG-stars} is the problem where $\mcX$ is the collection $\{S_1, S_2, S_3, \ldots\}$,
	and {\sc FHG-cliques} is the problem where $\mcX$ is the collection $\{K_2, K_3, K_4, \ldots\}$.
	In such a structure-constrained variant, the utility of a vertex is its degree in the required spanning subgraph divided by the size of its coalition.
\end{itemize}
\end{definition}

In this paper, we study the {\sc min-FHG} and {\sc Nash-FHG} problems from the perspectives of approximation algorithms and the hardness of approximation.
We henceforth assume that $n \ge 2$.
Since $G$ is connected, the single-part partition $\{V\}$ gives every vertex positive utility.
As any partition containing a singleton has zero egalitarian and Nash social welfare, we may restrict our attention to partitions without singletons.
It follows that the utility of any vertex in a partition is in the open interval $(0, 1)$.

\section{A greedy algorithm for {\sc FHG-stars}}
We present the Greedy Star Packing algorithm, denoted as {\sc GSP}, to construct a partition $\mcP$ containing exactly $|M|$ parts,
where $M$ is a maximum matching in the input graph $G$,
and the induced subgraph $G[P]$ on each part $P$ contains a $(|P| - 1)$-star.
We remark that at this point there is no particular welfare objective yet.
Our partition goal differs from that of existing star-packing algorithms~\cite{HKD86,HZC26b}, which seek to cover as many vertices as possible using stars of prescribed sizes.
In particular, our greedy algorithm seeks to avoid large stars by increasing the maximum allowed star size only when necessary.

At a high level, in the first step, the {\sc GSP} algorithm calls a known algorithm to compute a maximum matching $M$ in $G$,
and forms a $1$-star for each edge in $M$;
the unmatched vertices are pairwise non-adjacent and thus currently singletons (to be merged into some stars --- we disallow a singleton part in feasible partitions).
If there is no singleton, then the algorithm terminates and one sees that a desired partition is achieved.
Assume there are singletons to be addressed, i.e., the achieved collection of stars is not yet a partition.
At the beginning of the $k$-th step ($k = 2, 3, \ldots$), the achieved stars are all $(k-1)^-$-stars,
and the algorithm aims to {\em merge} singletons into existing stars to form as many $k$-stars as possible, using the following {\sc Augment$(k)$} operation.
When no operation is applicable, this $k$-th step ends and the achieved stars are all $k^-$-stars.
Furthermore, if no singletons remain, then the algorithm terminates;
otherwise, the algorithm enters the $(k+1)$-st step.

\begin{figure}[h]
\centering{
  \setlength{\unitlength}{1bp}%
  \begin{picture}(292.93, 65.53)(0,0)
  \put(0,0){\includegraphics{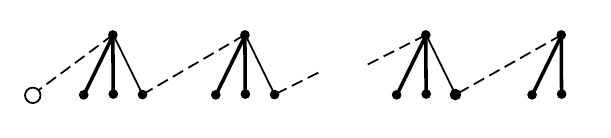}}
  \put(55.68,50.98){\fontsize{11.38}{13.66}\selectfont $c_1$}
  \put(152.60,33.07){\fontsize{11.38}{13.66}\selectfont $\ldots$}
  \put(119.06,50.98){\fontsize{11.38}{13.66}\selectfont $c_2$}
  \put(205.88,50.98){\fontsize{11.38}{13.66}\selectfont $c_j$}
  \put(5.67,27.81){\fontsize{11.38}{13.66}\selectfont $v$}
  \put(41.56,8.12){\fontsize{11.38}{13.66}\selectfont $S_k^1$}
  \put(191.07,8.12){\fontsize{11.38}{13.66}\selectfont $S_k^j$}
  \put(270.89,50.98){\fontsize{11.38}{13.66}\selectfont $c$}
  \put(256.08,8.12){\fontsize{11.38}{13.66}\selectfont $S$}
  \put(106.57,8.12){\fontsize{11.38}{13.66}\selectfont $S_k^2$}
  \end{picture}%
}
\caption{An augmenting configuration of $j$ distinct $k$-stars $S_k^1$, $S_k^2$, $\ldots$, $S_k^j$
	(here shown $k = 3$, solid edges are in the stars, dashed edges are in $G$ but not in any stars),
	where a satellite of $S_k^i$ is adjacent to the center of $S_k^{i+1}$ for every $i = 1, 2, \ldots, j-1$.
	When a singleton $v$ is adjacent to the center $c_1$ of $S_k^1$ and a satellite of $S_k^j$ is adjacent to the center $c$ of a $(k-1)$-star $S$,
	the operation {\sc Augment$(k)$} swaps $v$ along the AC$(k)$ to make $S$ a $k$-star.
	Dashed edges show the singleton $v$ joining $S_k^1$ and one satellite from each $k$-star moving to the next star.
	The last star $S$ gains a satellite and becomes a $k$-star.\label{fig01}}
\end{figure}

\begin{definition}[Augmenting configuration of $k$-stars, AC$(k)$]
\label{def03}
Given a sequence of $j \ge 1$ distinct $k$-stars $S_k^1$, $S_k^2$, $\ldots$, $S_k^j$,
if a satellite of $S_k^i$ is adjacent to the center of $S_k^{i+1}$ for every $i = 1, 2, \ldots, j-1$ (see Figure~\ref{fig01} for an illustration),
then this sequence forms an augmenting configuration of $k$-stars, abbreviated as AC$(k)$.
\end{definition}

We remark that a single $k$-star is regarded as a trivial AC$(k)$.
For the current collection of stars in the $k$-th step, we can implicitly construct a digraph $\mcH$ on the $k$-stars,
such that if a star $S$ has a satellite adjacent to the center of another star $S'$ then $S$ has an arc towards $S'$.
This way, an AC$(k)$ of $j$ $k$-stars corresponds to a simple directed path of order $j$ in $\mcH$.

\begin{definition}[Operation {\sc Augment$(k)$}]
\label{def04}
When a singleton $v$ is adjacent to the center of a $(k-1)$-star $S$,
or there is an AC$(k)$ such that $v$ is adjacent to the center of the first $k$-star $S_k^1$ in the AC
and a satellite of the last $k$-star $S_k^j$ in the AC is adjacent to the center of a $(k-1)$-star $S$,
we say that $v$ is {\em adjacent} to $S$ through an AC$(k)$ (see Figure~\ref{fig01} for an illustration).
Note in the former case that the AC$(k)$ is empty, and $v$ is added directly to $S$.
In the latter case, the operation {\sc Augment$(k)$} swaps $v$ to be a satellite of $S_k^1$,
swaps the satellite of $S_k^1$ adjacent to the center of $S_k^2$ to become a satellite of $S_k^2$,
and so on, and swaps the satellite of $S_k^j$ adjacent to the center of $S$ to become a satellite of $S$
(in Figure~\ref{fig01}, thin solid edges are replaced by the dashed edges so that $j+1$ $k$-stars are formed).
\end{definition}

One sees that in the above definition, operation {\sc Augment$(k)$} has the net effect of {\em merging} the singleton $v$ into the $(k-1)$-star $S$ to make $S$ a $k$-star.
A high-level description of the {\sc GSP} algorithm is depicted in Algorithm~\ref{algo1}.

\begin{algorithm}[htbp]
\caption{The {\sc Greedy Star Packing} ({\sc GSP}) algorithm.\label{algo1}}
\begin{algorithmic}[1]
\Require
	$G = (V, E)$;
\Ensure
	A partition $\mcP$ of the vertices into vertex-disjoint stars.
\State Compute a maximum matching $M$ of $G$;
\State initialize $\mcP$ using $M$ and identify the singletons $V \setminus V(\mcP)$;
\For{($k = 2$ to $n$, referred to as the $k$-th step)}
	\If{($V \setminus V(\mcP) = \emptyset$)}
		\State break;
	\EndIf
	\While{(an {\sc Augment$(k)$} operation is applicable)}
		\State apply the operation to update $\mcP$;
	\EndWhile
\EndFor
\State \Return $\mcP$.
\end{algorithmic}
\end{algorithm}

When applying {\sc Augment$(2)$}, either endpoint of a $1$-star can serve as the center, with the other as its satellite.
We have the following observations on the operation {\sc Augment$(k)$} and the {\sc GSP} algorithm.

\begin{observation}
\label{obs01}
For each $k = 2, 3, \ldots$, every {\sc Augment$(k)$} operation
\begin{itemize}
\parskip=0pt
\item
	maintains the total number of stars at $|M|$;
\item
	grows a $(k-1)$-star into a $k$-star and every $k$-star is grown by an {\sc Augment$(k)$} operation;
\item
	reduces the number of singletons by one;
\item
	when $k = 2$, sets exactly one endpoint of the involved $1$-star as the star center;
\item
	does not change the center of any $2^+$-star;
\item
	does not involve any $(k-2)^-$-star.
\end{itemize}
\end{observation}
\begin{proof}
These statements follow directly from the definition.
For the fourth and fifth statements, consider an edge $uv \in M$.
If it is involved in an {\sc Augment$(2)$} operation, then one endpoint say $u$ is taken as the center of the $1$-star, which then grows into a $2$-star centered at $u$.
Subsequent operations only add or swap satellites to the resulting $2$-star;
$u$ remains a center and $v$ remains a satellite, possibly of another star.
\end{proof}

\begin{observation}
\label{obs02}
For each $k = 2, 3, \ldots$, at the end of the $k$-th step,
\begin{itemize}
\parskip=0pt
\item
	the achieved stars are $k^-$-stars;
\item
	every singleton is adjacent to at least one center of a $k$-star and has no other neighbors;
\item
	when $k \ge 3$, a satellite of a $k$-star can be adjacent to only the centers of $(k-1)^+$-stars;
\item
	when $k \ge 3$, if a satellite of a $k$-star is adjacent to the center of the first $(k-1)$-star in an AC$(k-1)$,
	then every satellite of the $(k-1)$-stars in this AC$(k-1)$ can be adjacent to only the centers of $(k-1)^+$-stars.
\end{itemize}
\end{observation}
\begin{proof}
The first statement is seen by the statements on an {\sc Augment$(k)$} operation in \Cref{obs01}.
For the second item, due to the connectivity of the input graph $G$ and the optimality of $M$, a singleton is adjacent to some centers of the stars.
If it is adjacent to a $(k-1)^-$-star, then a $k^-$-star should have been formed in an earlier step or in this $k$-th step, a contradiction.

When $k \ge 3$, if a satellite $v$ of a $k$-star $S$ is adjacent to a satellite of a $2^+$-star,
then the existence of such an edge connecting these two satellites contradicts the optimality of the matching $M$.
If $v$ is adjacent to the center of an $\ell$-star $S'$ for some $\ell \le k - 2$,
then the $\ell$-star $S'$ exists at the end of the $(\ell + 1)$-st step by the last statement of \Cref{obs01} and
we claim that it should be formed into an $(\ell+1)$-star in the $(\ell + 1)$-st step.

To prove this claim, we observe that if $v$ was a singleton at the end of the $(\ell + 1)$-st step,
then it could be added to $S'$ to form an $(\ell + 1)$-star in the $(\ell + 1)$-st step;
or if $v$ was a satellite of an $(\ell+1)$-star at the end of the $(\ell + 1)$-st step,
then it could be swapped to become a satellite of $S'$ to form an $(\ell + 1)$-star in the $(\ell + 1)$-st step, both contradictions.
Therefore, $v$ was a satellite of an $\ell^-$-star at the end of the $(\ell + 1)$-st step, which is not involved in any {\sc Augment} operation after the $(\ell + 1)$-st step,
and thus $v$ has no way to become a satellite of the $k$-star $S$, again a contradiction.
This proves the claim, and consequently shows that a satellite of a $k$-star can be adjacent to only the centers of $(k-1)^+$-stars.

The last statement follows by a similar argument.
Indeed, if a satellite of these $(k-1)$-stars in the AC$(k-1)$ is adjacent to the center of some $\ell$-star $S'$ with $\ell \le k-2$,
then $S'$ should be formed into an $(\ell+1)$-star before the $k$-star is formed.
\end{proof}

\begin{theorem}
\label{thm01}
On the input graph $G = (V, E)$, the {\sc GSP} algorithm runs in $O(|V|^5)$ time.
\end{theorem}
\begin{proof}
Note that each {\sc Augment$(k)$} operation reduces the number of singletons by one, and thus the total number of executed operations is in $O(|V|)$.
There are $O(|V|^2)$ pairs of a singleton and a $(k-1)$-star, and for each pair,
finding an AC$(k)$ for an operation {\sc Augment$(k)$} can be done in $O(|V|^2)$ time by a breadth-first search in the graph $\mcH$ and executing it in $O(|V|)$ time.
Thus the overall running time of the {\sc GSP} algorithm is in $O(|V|^5)$.
\end{proof}

From the last statement in Observation~\ref{obs02},
we can assume the involved AC$(k-1)$'s are {\em maximal}, i.e.,
all the satellites of the last $(k-1)$-star are adjacent to the centers of the $(k-1)$-stars in these AC$(k-1)$'s and the $k^+$-star.
Furthermore, we can identify all $(k-1)$-stars belonging to such maximal AC$(k-1)$'s via an implicit breadth-first search in $O(|V|^2)$ time.

\begin{definition}[$k$-Closure, $\mcC(k)$]
\label{def05}
In the final partition $\mcP$ produced by the {\sc GSP} algorithm,
for each $k \ge 3$, a $(k-1)$-star is {\em Type-$2$} if it belongs to at least one AC$(k-1)$ whose first $(k-1)$-star has its center adjacent to a satellite of a $k$-star.
All the other $(k-1)$-stars are {\em Type-$1$}.

For each $k \ge 3$, let $C_k$ and $L_k$ denote the set of the centers and the set of the satellites of all the Type-$1$ $k$-stars and Type-$2$ $(k-1)$-stars in the final partition $\mcP$,
respectively.
The {\em $k$-Closure} denoted $\mcC(k)$ is the subgraph induced by $C_k \cup L_k$, i.e., $\mcC(k) = G[C_k \cup L_k]$.
Furthermore,
\[
C_{k^+} = \cup_{j \ge k} C_j, \quad \mcC(k^+) = G[\cup_{j \ge k} (C_j \cup L_j)].
\]
\end{definition}

\begin{lemma}
\label{lemma01}
For each $k \ge 3$, $L_k$ is an independent set in the input graph $G$ and its vertices can be adjacent to only the vertices in $C_{k^+}$.
\end{lemma}
\begin{proof}
Recall that $L_k$ is the set of the satellites of all the Type-$1$ $k$-stars and the Type-$2$ $(k-1)$-stars in the final partition $\mcP$ produced by the {\sc GSP} algorithm.
So two satellites from two different stars cannot be adjacent due to the optimality of the matching $M$.
For the same reason, two satellites from a $3^+$-star cannot be adjacent.
For the two satellites in a Type-$2$ $2$-star $S'$, if they are adjacent,
then a $3$-star $S$ and the $2$-stars in the AC$(2)$ ending at $S'$ together violate the optimality of the matching $M$, a contradiction.
Therefore, $L_k$ is an independent set.

Each vertex of $L_k$ is adjacent to the centers of some $(k-1)^+$-stars, but not any Type-$1$ $(k-1)$-stars by definition.
That is, these $(k-1)^+$-stars are in $\mcC(k^+)$.
\end{proof}

\section{A $2$-approximation algorithm for {\sc min-FHG}}
In this section we present a $2$-approximation algorithm for the FHGs on general graphs to maximize the egalitarian social welfare, i.e., the {\sc min-FHG} problem.
The {\sc GSP} algorithm in the last section is useful.
We use $\mcP$ to denote a solution produced by a polynomial-time algorithm, and $ALG$ to denote its egalitarian social welfare $ESW(\mcP)$.
We also fix an optimal solution $\mcP^*$ for discussion, and let $OPT = ESW(\mcP^*)$.
It follows from $0 < ALG \le OPT < 1$ that if $ALG \ge \frac 12$, then $\mcP$ is a $2$-approximation.
In particular, if the maximum matching $M$ in the input graph $G$ is perfect, i.e., the solution $\mcP$ produced by the {\sc GSP} algorithm contains only $1$-stars,
then $\mcP$ is a $2$-approximation.

\begin{lemma}
\label{lemma02}
If the solution $\mcP$ produced by the {\sc GSP} algorithm contains only $t^-$-stars and at least one $t$-star, then $ALG \ge \frac 1{t+1}$, and if $t \ge 3$, then $OPT < \frac 1t$.
\end{lemma}
\begin{proof}
The minimum utility of $\mcP$ is at least $\frac 1{t+1}$, since each vertex has a neighbor in its star and each star has at most $t+1$ vertices.

When $t \ge 3$, since all stars of $\mcP$ are $t^-$-stars, there is no Type-$2$ $t$-star (see Definition~\ref{def05}), or equivalently every $t$-star is Type-$1$.
Consider the $t$-Closure $\mcC(t)$ which consists of some $(t-1)$-stars and at least one $t$-star, and thus $|L_t| > (t - 1) \cdot |C_t|$.
By the pigeonhole principle, there is at least one part $P^*$ in the optimal solution $\mcP^*$ such that $|L_t \cap P^*| > (t - 1) \cdot |C_t \cap P^*|$.
Lemma~\ref{lemma01} states that each vertex of $L_t$ can be adjacent to only the vertices in $C_t$.
It follows that for every vertex $u \in L_t \cap P^*$, its utility is at most
\[
\frac {|C_t \cap P^*|}{|P^*|} \le \frac {|C_t \cap P^*|}{|C_t \cap P^*| + |L_t \cap P^*|} < \frac 1t.
\]
This proves the lemma.
\end{proof}

\begin{lemma}
\label{lemma03}
If $OPT \ge \frac 12$, then the input graph $G$ admits a perfect $\{K_2, K_3\}$-packing, i.e., a solution in which every part induces either a $K_2$ or a $K_3$.
\end{lemma}
\begin{proof}
Let $P^*$ be a part in the optimal solution $\mcP^*$. 
We prove that the induced subgraph $G[P^*]$ admits a perfect $\{K_2, K_3\}$-packing.

We consider a maximum $\{K_2, K_3\}$-packing $\mcQ$ for $G[P^*]$ and assume for a contradiction that there is some vertex $u$ uncovered by $\mcQ$.
One sees that $u$ is not adjacent to a $K_3$ in $\mcQ$, since otherwise they can be replaced by two $K_2$'s to cover all four vertices, a contradiction.
Due to the connectivity of $G[P^*]$ and the maximality of $\mcQ$, $u$ can be adjacent to only the vertices in $K_2$'s in $\mcQ$.
On the other hand, since $OPT \ge \frac 12$, the degree of $u$ in $G[P^*]$ is strictly greater than the number of $K_2$'s in $\mcQ$.
It follows that $u$ is adjacent to both vertices of at least one $K_2$ in $\mcQ$, implying a $K_3$ can be formed to cover one more vertex, contradicting the maximality of $\mcQ$.
\end{proof}

Note that a maximum $\{K_2, K_3\}$-packing for the input graph $G$ can be computed in polynomial time, for example, by an algorithm of Hell and Kirkpatrick~\cite{HK84}.

\begin{theorem}
\label{thm02}
The combined algorithm integrating the {\sc GSP} algorithm (in Algorithm~\ref{algo1}) and the maximum $\{K_2, K_3\}$-packing algorithm by Hell and Kirkpatrick
is a $2$-approximation algorithm for the {\sc min-FHG} problem.
\end{theorem}
\begin{proof}
By calling the maximum $\{K_2, K_3\}$-packing algorithm of Hell and Kirkpatrick~\cite{HK84},
one can check whether a perfect packing is returned, and if so then $ALG \ge \frac 12$ and thus the achieved solution is a $2$-approximation.

If the packing is not perfect, then by Lemma~\ref{lemma03} $OPT < \frac 12$.
Let $\mcP$ denote the solution returned by the {\sc GSP} algorithm (Algorithm~\ref{algo1}), and assume its largest star is a $t$-star.
If $t \le 2$, then $ALG \ge \frac 13 > \frac 23 \cdot OPT$.
If $t \ge 3$, then by Lemma~\ref{lemma02} $OPT < \frac 1t$ and $ALG \ge \frac 1{t+1} > \frac t{t+1} \cdot OPT \ge \frac 34 \cdot OPT$.
This proves the performance ratio of $2 = \max\{2, \frac 32, \frac 43\}$.
\end{proof}

\section[A $2$-approximation algorithm for {\sc Nash-FHG}]{A $2$-approximation algorithm for {\sc Nash-FHG}}
We present a $2$-approximation algorithm for maximizing the Nash social welfare in FHGs on general graphs.
To this end, we prove that the {\sc GSP} algorithm (in Algorithm~\ref{algo1}) is an exact algorithm for {\sc Nash-FHG-stars} (see Definition~\ref{def02})
and show that for the input graph $G$ the optimal NSW of the structure-constrained variant {\sc Nash-FHG-stars} is
at least $\frac 12$ times the maximum NSW for the general {\sc Nash-FHG}.
We use $NSW_{\rm stars}(\mcP)$ to denote the Nash social welfare in {\sc Nash-FHG-stars}, evaluated using the stars.
The welfare $NSW(\mcP)$ evaluated on the induced subgraphs satisfies $NSW(\mcP) \ge NSW_{\rm stars}(\mcP)$.

\subsection{{\sc GSP} solves {\sc Nash-FHG-stars} exactly}
In this subsection we ignore taking the $|V|$-th root for the utilities and instead maximize the alternative objective $\sum_{v \in V} \ln \mu(v)$.
For exact optimization, the two objectives are equivalent.
Recall that $0 < \mu(v) < 1$ for every vertex in any solution containing only stars, and thus $\ln \mu(v) < 0$.

One sees that an $i$-star $S_i$ contributes
\[
\omega(i) = \ln\left(\frac i{i+1} \cdot (\frac 1{i+1})^i \right) = \ln i - (i+1) \ln(i+1)
\]
towards the objective.
For ease of argument, we let $a_0 = a_1 = \frac 12 \omega(1) = - \ln 2$ and the center and the satellite of a $1$-star have weight $a_0$ and $a_1$, respectively.
Subsequently, for $i \ge 2$, let
\[
a_i = \omega(i) - \omega(i-1) = (i+1) \ln \left(\frac i{i+1} \right) - \ln(i-1)
\]
and the center and the satellites of an $i$-star have weight $a_0,\allowbreak a_1,\allowbreak \ldots,\allowbreak a_i$, respectively.
This way, an $i$-star is viewed as having an additional satellite of weight $a_i$, compared against an $(i-1)$-star, i.e. $\omega(i) = \sum_{j=0}^i a_j$.
We note that $a_i < \ldots < a_2 < a_1 = a_0 < 0$.

Given a partition $\mcP$ for the {\sc FHG-stars}, we let $\mcP_i$ denote the sub-collection of all the $i$-star coalitions in $\mcP$, for $i = 1, 2, \ldots$.
That is, $\mcP = \bigcup_{i=1}^\infty \mcP_i$, and the objective value of $\mcP$ is
\[
\sum_{i=1}^\infty |\mcP_i| \cdot \omega(i).
\]
For each $(i+1)^+$-star in $\mcP$, we trim some satellites from it to make it an $i$-star and add it into a collection denoted by $\overline{\mcP}_i$.
We denote $\tilde{\mcP} = \mcP_1 \cup \mcP_2 \cup \ldots \cup \mcP_i \cup \overline{\mcP}_i$,
which is an $i^-$-star packing constructed from $\mcP$ for the input graph $G$.

Recall that the {\sc $i^-$-Star Packing} problem is to find a collection of vertex-disjoint $i^-$-stars in $G$ that {\em covers} the maximum number of vertices.
For each fixed $i \ge 1$, {\sc $i^-$-Star Packing} is polynomial-time solvable.

\begin{lemma}
\label{lemma04}
Let $\mcP$ be the solution produced by the {\sc GSP} algorithm for {\sc FHG-stars} on the input graph $G$.
For every $i \ge 1$, the collection $\tilde{\mcP} = \mcP_1 \cup \mcP_2 \cup \ldots \cup \mcP_i \cup \overline{\mcP}_i$ is an optimal solution to the {\sc $i^-$-Star Packing} problem on $G$.
\end{lemma}
\begin{proof}
When $i = 1$, we note that $\tilde{\mcP}$ is a maximum matching and thus it is a maximum $1$-star packing.

When $i \ge 2$, if $\overline{\mcP}_i = \emptyset$, then $\tilde{\mcP}$ is trivially a maximum $i^-$-star packing that covers all the vertices.
We assume below $\overline{\mcP}_i \ne \emptyset$.
Let $L = \bigcup_{j \ge i+1} L_j$ and $C = C_{(i+1)^+}$.
By Lemma~\ref{lemma01}, every neighbor of a vertex in $L$ lies in $C$.
Thus, covering distinct vertices of $L$ requires distinct packing edges between $L$ and $C$.
Since at most $i$ packing edges are incident to each vertex of $C$, at most $i|C|$ vertices of $L$ can be covered.
By Definition~\ref{def05}, each center in $C$ retains exactly $i$ satellites in $L$ after trimming, and all trimmed satellites belong to $L$.
Thus $\tilde{\mcP}$ covers $i|C|$ vertices of $L$ and all vertices outside $L$, proving its optimality.
\end{proof}

\begin{lemma}
\label{lemma05}
The {\sc GSP} algorithm is an exact algorithm for {\sc Nash-FHG-stars}.
\end{lemma}
\begin{proof}
We recall that for {\sc Nash-FHG-stars},
given the partition $\mcP$ produced by the {\sc GSP} algorithm and $\mcP_i$ denoting its sub-collection of all the $i$-star coalitions, for $i = 1, 2, \ldots$,
i.e., $\mcP = \bigcup_{i=1}^\infty \mcP_i$, then the objective value of $\mcP$ is
\[
ALG = \sum_{i=1}^\infty |\mcP_i| \cdot \omega(i).
\]
Let $\mcP^* = \bigcup_{i=1}^\infty \mcP^*_i$ be an optimal solution achieving the maximum objective value $OPT$.

By Lemma~\ref{lemma04}, for each $i = 1, 2, \ldots$, we have
\begin{equation}
\label{eq01}
\sum_{j=1}^i (j+1) |\mcP_j| + (i+1) \sum_{j=i+1}^n |\mcP_j| \ge \sum_{j=1}^i (j+1) |\mcP^*_j| + (i+1) \sum_{j=i+1}^n |\mcP^*_j|.
\end{equation}

Noting that $a_i = \omega(i) - \omega(i-1)$ and
\begin{equation}
\label{eq02}
a_i < a_{i-1} < \ldots < a_2 < a_1 = a_0 = - \ln 2,
\end{equation}
we see that for each $i \ge 1$, a $j$-star contains exactly $1 + \min\{i,j\}$ vertices of weight at least $a_i$.
The two terms on each side of Eq.~(\ref{eq01}) count such vertices in $j$-stars with $j \le i$ and $j > i$, respectively.
It follows that the number of vertices of weight at least $a_i$ in $\mcP$ is no smaller than that in $\mcP^*$.
In other words, denoting by $a_k(\mcP)$ the $k$-th largest vertex weight in $\mcP$, we have
\[
a_k(\mcP) \ge a_k(\mcP^*), \qquad k = 1, 2, \ldots, n,
\]
and hence the total vertex weights of the two partitions satisfy
\[
ALG = \sum_{k=1}^n a_k(\mcP) \ge \sum_{k=1}^n a_k(\mcP^*) = OPT.
\]

This proves that the {\sc GSP} algorithm (Algorithm~\ref{algo1}) produces an optimal solution to the {\sc Nash-FHG-stars} problem.
\end{proof}

\subsection[Approximation for {\sc Nash-FHG}]{Approximation for {\sc Nash-FHG}}
\begin{lemma}
\label{lemma06}
For the input graph $G = (V, E)$, the solution $\mcP$ produced by the {\sc GSP} algorithm satisfies
\[
NSW_{{\rm stars}}(\mcP) \ge \frac 12 \prod_{v \in V} \left( \frac {\deg(v)}{|V|} \right)^{\frac 1{|V|}}.
\]
\end{lemma}
\begin{proof}
The product $\prod_{v \in V} \left( \frac {\deg(v)}{|V|} \right)^{\frac 1{|V|}}$ is the Nash social welfare of the single-part partition $\{V\}$.

We use the adjacency restrictions of the closures and treat $1$-stars and Type-$1$ $2$-stars separately.
We assume all the stars in $\mcP$ are $(k-1)^-$-stars,
and let $\mcP_i$ denote the sub-collection of all the $i$-stars in $\mcP$, for $i = 1, 2, \ldots, k-1$.
Recall Definition~\ref{def05} where we define two different types of $i$-stars for $i \ge 2$ and
the closure $\mcC(i)$ for $i \ge 3$ containing all the Type-$1$ $i$-stars and all the Type-$2$ $(i-1)$-stars.
Let $\mcP'_2$ denote the sub-collection of all the Type-$1$ $2$-stars in $\mcP$.
We evaluate the utility of a vertex using only star edges by distinguishing its host star in $\mcP_1$, $\mcP'_2$, or $\mcC(i)$ for $i \ge 3$.

In $\mcC(i)$, each satellite has utility at least $1/(i+1)$, and each center has utility at least $(i-1)/i$.
Each of the two vertices of a $1$-star has utility $1/2$, and each of the two satellites and the center of a Type-$1$ $2$-star have utilities $1/3$ and $2/3$, respectively.
In the products and ratios below, indices corresponding to empty closures are omitted.
The Nash social welfare of $\mcP$ is
\[
NSW_{{\rm stars}}(\mcP) \ge \left[(\tfrac 12)^{2 |\mcP_1|} \cdot (\tfrac 13)^{2 |\mcP'_2|} \cdot (\tfrac 23)^{|\mcP'_2|}
 \cdot \prod_{i=3}^k (\tfrac 1{i+1})^{|L_i|} \cdot \prod_{i=3}^k (\tfrac {i-1}i)^{|C_i|}\right]^{\frac 1{|V|}}.
\]
On the other hand, by $0 < \frac {\deg(v)}{|V|} < 1$ and Lemma~\ref{lemma01}, we have
\[
\prod_{v \in V} \tfrac {\deg(v)}{|V|}
 \le \prod_{v \in \cup_{i=3}^k L_i} \tfrac {\deg(v)}{|V|}
 \le \prod_{i=3}^k \left(\frac {\sum_{j=i}^k |C_j|}{\sum_{j=i}^k |C_j| + \sum_{j=i}^k |L_j|} \right)^{|L_i|}
 \le \prod_{i=3}^k \left(\frac {|C_i|}{|C_i| + |L_i|}\right)^{|L_i|},
\]
where the last inequality follows because $|C_i|/(|C_i|+|L_i|)$ is nonincreasing in $i$ over nonempty closures.
Using the fact that $\frac 1{i+1} \le \frac {|C_i|}{|C_i| + |L_i|} \le \frac 1i$, we combine the above two inequalities into the following:
\[
\begin{aligned}
\frac {NSW_{{\rm stars}}(\mcP)}{\prod_{v \in V} \left(\tfrac {\deg(v)}{|V|}\right)^{\frac 1{|V|}}}
	&\ge \left[
 (\tfrac 12)^{2 |\mcP_1|} \cdot (\tfrac 13)^{2 |\mcP'_2|} \cdot (\tfrac 23)^{|\mcP'_2|} \cdot \prod_{i=3}^k (\tfrac i{i+1})^{|L_i|} \cdot \prod_{i=3}^k (\tfrac {i-1}i)^{|C_i|}
	\right]^{\frac 1{|V|}}\\
	&\ge \Bigg[ (\tfrac 12)^{2 |\mcP_1|} \cdot (\tfrac 13)^{2 |\mcP'_2|} \cdot (\tfrac 23)^{|V| - 2 |\mcP_1| - 2 |\mcP'_2|} \Bigg]^{\frac 1{|V|}}.
\end{aligned}
\]

Substituting $|\mcP'_2|=0$ into the preceding bound gives the desired lower bound of $1/2$.
Now suppose $\mcP'_2$ is nonempty and choose a satellite $x$ of maximum degree among the satellites of the stars in $\mcP'_2$.
Consider any satellite $y$ of another star in $\mcP'_2$.
In each of these two stars, match the center to its other satellite, and choose one edge from each remaining star.
By Observation~\ref{obs01}, this gives a matching of size $|M|$, so it is maximum and leaves both $x$ and $y$ unmatched.
Every neighbor of $x$ or $y$ is matched, since otherwise we could add an edge to the matching.
For each matching edge $uv$, there are at most two edges from $\{x,y\}$ to $\{u,v\}$.
If there were at least three, we could match $x$ and $y$ to different endpoints of $uv$, replacing $uv$ by two disjoint edges, contradicting the maximality of $M$.
Since every neighbor of $x$ or $y$ is matched, summing over all the $|M|$ matching edges gives $\deg(x) + \deg(y) \le 2|M|$.
By the choice of $x$, we have $\deg(y) \le \deg(x)$.
Since the matching covers $2|M|$ vertices, we obtain
\[
2\deg(y) \le \deg(x) + \deg(y) \le 2|M| \le n.
\]
Thus $y$ has utility at most $1/2$ in $\{V\}$ and has star utility $1/3$, so its factor in the product for the welfare ratio is at least $2/3$.

Each vertex in a $1$-star contributes a factor of at least $n/(2(n-1))$ to the welfare ratio, since its star utility is $1/2$ and its utility in $\{V\}$ is at most $(n-1)/n$.
In any $2^+$-star other than the one containing $x$, every vertex contributes a factor of at least $2/3$.
For a star in a closure this follows from the preceding bound, and for a star in $\mcP'_2$ it follows from the satellite bound just proved and the center's star utility of $2/3$.
If such a star exists, then $n \ge 6$, so $2/3 \ge n/(2(n-1))$.
Thus all $n-3$ vertices outside the star containing $x$ contribute factors of at least $n/(2(n-1))$.
The three vertices of that star have star utilities $1/3$, $1/3$, and $2/3$, and each has utility at most $(n-1)/n$ in $\{V\}$.
Since $(1-1/n)^n \le 1/e < 16/27$, we obtain
\[
\left(\frac {NSW_{\rm stars}(\mcP)}{NSW(\{V\})}\right)^n
	\ge \left(\frac n{2(n-1)}\right)^{n-3} \frac {2}{27}\left(\frac n{n-1}\right)^3
	= \left(\frac 12\right)^n \frac {16/27}{(1-1/n)^n}
 	\ge \left(\frac 12\right)^n.
\]
This proves the lemma.
\end{proof}

\begin{theorem}
\label{thm03}
The {\sc GSP} algorithm is a $2$-approximation algorithm for the {\sc Nash-FHG} problem.
\end{theorem}
\begin{proof}
For the input graph $G = (V, E)$, let $\mcP^*$ be an optimal solution to the {\sc Nash-FHG} problem,
and assume the parts in $\mcP^*$ are $P_1^*, P_2^*, \ldots, P_\ell^*$, where $\ell \ge 1$.
It follows that on the induced subgraph $G[P_j^*]$ on each part $P^*_j$, the single-part partition $\{P_j^*\}$ is optimal to the {\sc Nash-FHG} problem,
and its Nash social welfare is $NSW(\{P^*_j\}) = \prod_{v \in P^*_j} \left(\tfrac {\deg_{G[P_j^*]}(v)}{|P^*_j|}\right)^{\frac 1{|P_j^*|}}$.

On this induced subgraph $G[P_j^*]$, let $\mcP^j$ be an optimal solution to the {\sc Nash-FHG-stars} problem.
By Lemma~\ref{lemma06}, we have $NSW_{{\rm stars}}(\mcP^j) \ge \frac 12 \cdot NSW(\{P_j^*\})$.
Since the union $\bigcup_{j=1}^\ell \mcP^j$ is a feasible solution to {\sc Nash-FHG-stars} for the graph $G$,
the solution $\mcP$ produced by the {\sc GSP} algorithm satisfies $NSW_{{\rm stars}}(\mcP) \ge NSW_{{\rm stars}}(\bigcup_{j=1}^\ell \mcP^j)$ by Lemma~\ref{lemma05}.
Note that the star welfare on $G[P_j^*]$ is computed using the $|P_j^*|$-th root,
while the star welfare of the combined partition is the weighted geometric mean of the local welfare values, with weights $|P_j^*|/|V|$.
Putting together,
\[
NSW(\mcP) \ge NSW_{\rm stars}(\mcP)
 \ge \prod_{j=1}^\ell \left(NSW_{{\rm stars}}(\mcP^j) \right)^{\tfrac {|P^*_j|}{|V|}}
 \ge \prod_{j=1}^\ell \left(\frac 12 \cdot NSW(\{P_j^*\}) \right)^{\tfrac {|P^*_j|}{|V|}}
 = \frac 12 \cdot NSW(\mcP^*).
\]
This proves the approximation ratio.
\end{proof}

Lastly, we remark that both approximation ratios of $2$ are asymptotically tight on the complete graph $K_n$ with $n = 6m + 2$.
Every perfect $\{K_2,K_3\}$-packing contains an edge as a part since $3$ does not divide $n$, so the algorithm in Theorem~\ref{thm02} returns a partition with ESW $\frac 12$.
For {\sc Nash-FHG}, {\sc GSP} returns a perfect matching with NSW $\frac 12$.
The single-part partition maximizes every vertex's utility at $(n-1)/n$, so both ratios are $2 - 2/n$.

\section[Inapproximability results]{Inapproximability results}
We prove that {\sc min-FHG} cannot be approximated within any constant factor smaller than $4/3$ on graphs of maximum degree $4$, unless P $=$ NP,
and that {\sc Nash-FHG} is APX-hard on graphs of maximum degree $5$.
The first result is established through a gap-preserving reduction from a variant of {\em $3$-Dimensional Matching} in which each element appears in exactly three triples.
The second is established through a gap-preserving reduction from a variant of {\em $3$-Set Packing} in which
each set has exactly three elements and each element appears in exactly two sets. 
%
%
%

\subsection[Inapproximability of {\sc min-FHG}]{Inapproximability of {\sc min-FHG}}
In this section, we prove that the {\sc FHGs} to maximize the egalitarian social welfare
cannot be approximated within any constant factor smaller than $\frac 43$ on graphs with maximum degree $4$, unless P $=$ NP.
We prove this by a gap-preserving reduction from a variant of the {\em $3$-Dimensional Matching} problem,
in which each element appears in exactly three triples.

\begin{definition}[{\sc $3$-DM}]
\label{def06}
An instance of the {\sc $3$-DM} problem consists of three pairwise disjoint sets $X$, $Y$, $Z$ each of $q$ elements and a set of triples $T \subset X \times Y \times Z$.
The problem asks whether there exists a subset $M \subseteq T$ of size $q$ such that no two triples in $M$ share any common element.

When every set element appears in at most $B$ triples, the variant is denoted as {\sc $3$-DM-$B$}.
\end{definition}

\begin{figure}[ht]
\centering\scalebox{0.9}{
  \setlength{\unitlength}{1bp}%
  \begin{picture}(251.86, 97.55)(0,0)
  \put(0,0){\includegraphics{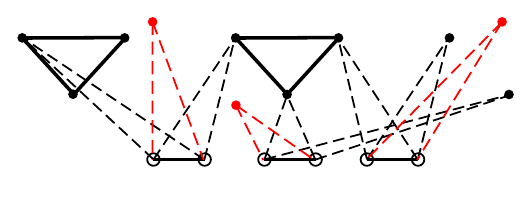}}
  \put(99.91,82.99){\fontsize{11.38}{13.66}\selectfont $v_{i1}$}
  \put(141.11,45.16){\fontsize{11.38}{13.66}\selectfont $v_{i2}$}
  \put(168.27,77.26){\fontsize{11.38}{13.66}\selectfont $v_{i3}$}
  \put(68.70,8.12){\fontsize{11.38}{13.66}\selectfont $x$}
  \put(5.67,82.99){\fontsize{11.38}{13.66}\selectfont $v_{j1}$}
  \put(93.29,8.12){\fontsize{11.38}{13.66}\selectfont $x'$}
  \put(146.56,8.12){\fontsize{11.38}{13.66}\selectfont $y'$}
  \put(121.97,8.12){\fontsize{11.38}{13.66}\selectfont $y$}
  \put(195.73,8.12){\fontsize{11.38}{13.66}\selectfont $z'$}
  \put(171.14,8.12){\fontsize{11.38}{13.66}\selectfont $z$}
  \end{picture}%
}
\caption{The graph $G$ constructed from the instance of {\sc $3$-DM-$3$}.
	Here we show the triple gadget for $t_i = (x, y, z)$, in which there is a triangle on the three private vertices $v_{i1}, v_{i2}, v_{i3}$,
	and the private vertices are connected to the corresponding element vertices $w, w'$, respectively.
	All these edges are in the graph $G$, with those connecting an element vertex and a private vertex dashed.\label{fig02}}
\end{figure}

The {\sc $3$-DM} problem is NP-hard, even for the variant {\sc $3$-DM-$B$} when $B \ge 3$.
By Theorem~2.7 of~\cite{BF14}, this hardness result holds even when every element appears in exactly three triples.
Given such an instance of {\sc $3$-DM-$3$}, we construct a graph $G = (V, E)$ for the {\sc min-FHG} problem as follows (see Figure~\ref{fig02} for an illustration).
\begin{itemize}
\parskip=0pt
\item (Element gadgets) For each element $w \in X\cup Y \cup Z$, create two {\em element} vertices $w$ and $w'$ in $V$ connected by an edge $(w, w')$ in $E$.
\item (Triple gadgets) For every triple $t_i = (x, y, z) \in T$,
	create three {\em private} vertices $v_{i1}$, $v_{i2}$ and $v_{i3}$ corresponding to the three elements $x, y$ and $z$ and a triangle on them;
	then add two edges to connect each private vertex $v_{ij}$ to the corresponding element vertices $w$ and $w'$.
	See Figure~\ref{fig02} for an illustration.
\end{itemize}

In the constructed graph $G$, every vertex has degree $4$.

\begin{lemma}
\label{lemma07}
For the constructed graph $G$, if a partition has its $ESW > \frac 12$,
then every coalition induces a triangle,
and the pair of element vertices $w$ and $w'$ for every element $w \in X \cup Y \cup Z$ is in the same coalition together with a corresponding private vertex. 
\end{lemma}
\begin{proof}
Let $\mcP$ be the partition with $ESW > \frac 12$, and consider an element $x \in X$ which is in three triples $t_i$, $t_j$ and $t_k$.
Let $P$ be the coalition containing the element vertex $x$, and consider the induced subgraph $G[P]$.
From $ESW > \frac 12$, we conclude that $|P| \ge 3$, $G[P]$ is connected, and every vertex has degree at least $2$ in its own coalition.

If $x' \notin P$, then at least two of $v_{i1}, v_{j1}$ and $v_{k1}$ are in $P$, leaving $x'$ with at most one neighbor in its own coalition, a contradiction.
Thus $x' \in P$.

Since the degree of $x$ in $G$ is $4$, we distinguish three cases.

If $\deg(x) = 2$ in $G[P]$, then from $ESW > \frac 12$ we have $|P| \le 3$, and therefore,
$x, x'$ and exactly one of the corresponding private vertices $v_{i1}$, $v_{j1}$ and $v_{k1}$ form $P$.

Note that apart from $x$ and $x'$, the three private vertices have neighbors only in their respective triple gadgets.

If $\deg(x) = 3$ in $G[P]$, then from $ESW > \frac 12$ we have $|P| \le 5$ and, without loss of generality, $\{x, x', v_{i1}, v_{j1}\} \subseteq P$.
Furthermore, due to $|P| \le 5$, at least one of $v_{i1}$ and $v_{j1}$ has degree only two in $G[P]$, a contradiction to $ESW > \frac12$.

If $\deg(x) = 4$ in $G[P]$, then from $ESW > \frac 12$ we have $|P| \le 7$ and $\{x, x', v_{i1}, v_{j1}, v_{k1}\} \subseteq P$.
Similarly, due to $|P| \le 7$, at least one of $v_{i1}, v_{j1}$ and $v_{k1}$ has degree only two in $G[P]$, a contradiction to $ESW > \frac 12$.

The same argument applies to the elements in $Y$ and $Z$.
Every remaining coalition consists only of private vertices and thus induces a triangle, since it is connected and has at least three vertices.
\end{proof}

\begin{theorem}
\label{thm04}
It is NP-hard to approximate the {\sc min-FHG} problem within any constant factor smaller than $\frac 43$, even on graphs with maximum degree $4$.
\end{theorem}
\begin{proof}
Given an instance of {\sc $3$-DM-$3$}, in which the three sets are $X, Y$ and $Z$, and a set $T$ of $3q$ triples, we have constructed a graph $G$ as described above.
If the instance is a yes-instance, that is, there is a three-dimensional matching $M \subseteq T$ of size $q$,
then for each triple $t_i = (x, y, z) \in M$, we form three coalitions $\{v_{i1}, x, x'\}$, $\{v_{i2}, y, y'\}$ and $\{v_{i3}, z, z'\}$;
for each triple $t_j = (x, y, z) \notin M$, we form one coalition $\{v_{j1}, v_{j2}, v_{j3}\}$.
These coalitions form a partition with $ESW = \frac 23$.

On the other hand, suppose there exists a partition $\mcP$ for the constructed graph $G$ with $ESW(\mcP) > \frac 12$.
We show next that the {\sc $3$-DM-$3$} instance is a yes-instance.

First, by Lemma~\ref{lemma07}, for each element $w$, the pair of element vertices $w, w'$ and a corresponding private vertex are in the same coalition that induces a triangle.

Next, consider the three private vertices $v_{i1}, v_{i2}, v_{i3}$ in the triple gadget for $t_i = (x, y, z)$.
If $\{v_{i1}, x, x'\}$ is a coalition in $\mcP$, then both $\{v_{i2}, y, y'\}$ and $\{v_{i3}, z, z'\}$ are coalitions too,
since each coalition induces a triangle and private vertices from different triple gadgets are not adjacent.
That is, either all three private vertices are in coalitions together with their respective element vertices, or they form a coalition themselves.
The subset of triples for each of which the three vertices do not form a coalition is thus a matching covering every element.

In summary, it is NP-hard to decide whether the constructed graph $G$ has a partition with its $ESW = \frac 23$ or only partitions with $ESW \le \frac 12$,
implying the {\sc min-FHG} problem is not approximable within any constant factor smaller than $\frac 43$, unless P $=$ NP.
\end{proof}

\subsection{APX-hardness of {\sc Nash-FHG}}
In this section, we prove that the {\sc Nash-FHG} problem is APX-hard on graphs with maximum degree $5$,
via a gap-preserving reduction from a variant of the $3$-Set Packing problem, in which each ground element appears in exactly two given sets, a restriction of {\sc $3$-Set Packing-$2$}.
The derived explicit lower bound on the approximation ratio, unless P $=$ NP, is $1.000371$.

\begin{definition}[{\sc Set Packing}]
\label{def07}
Given a collection $\mcC$ of subsets of a finite ground set $U$,
the maximum {\sc Set Packing} problem aims to find a maximum-cardinality collection $\mcC' \subseteq \mcC$ of pairwise disjoint subsets.
If each set in $\mcC$ has size at most $k$, the problem is denoted as {\sc $k$-Set Packing}.
Furthermore, if every element of $U$ appears in at most $B$ sets in $\mcC$, then the problem is denoted as {\sc $k$-Set Packing-$B$}.
\end{definition}

\begin{figure}[ht]
\centering{
  \setlength{\unitlength}{1bp}%
  \begin{picture}(331.73, 153.73)(0,0)
  \put(0,0){\includegraphics{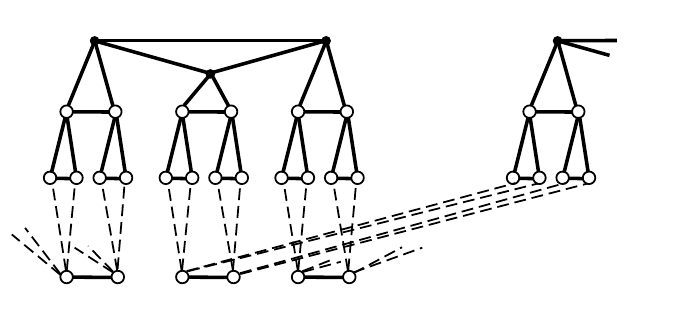}}
  \put(42.94,138.74){\fontsize{11.38}{13.66}\selectfont $v_{i1}$}
  \put(94.65,123.73){\fontsize{11.38}{13.66}\selectfont $v_{i2}$}
  \put(148.21,139.17){\fontsize{11.38}{13.66}\selectfont $v_{i3}$}
  \put(23.24,8.12){\fontsize{11.38}{13.66}\selectfont $w_{i1}$}
  \put(18.14,105.61){\fontsize{11.38}{13.66}\selectfont $u_{i1}$}
  \put(53.85,104.42){\fontsize{11.38}{13.66}\selectfont $u'_{i1}$}
  \put(109.41,104.42){\fontsize{11.38}{13.66}\selectfont $u'_{i2}$}
  \put(73.70,105.61){\fontsize{11.38}{13.66}\selectfont $u_{i2}$}
  \put(168.94,104.42){\fontsize{11.38}{13.66}\selectfont $u'_{i3}$}
  \put(133.22,105.61){\fontsize{11.38}{13.66}\selectfont $u_{i3}$}
  \put(37.19,76.04){\fontsize{11.38}{13.66}\selectfont $a'_{i1}$}
  \put(13.38,76.04){\fontsize{11.38}{13.66}\selectfont $a_{i1}$}
  \put(68.93,76.04){\fontsize{11.38}{13.66}\selectfont $a_{i2}$}
  \put(92.74,76.04){\fontsize{11.38}{13.66}\selectfont $a'_{i2}$}
  \put(124.49,76.04){\fontsize{11.38}{13.66}\selectfont $a_{i3}$}
  \put(152.27,76.04){\fontsize{11.38}{13.66}\selectfont $a'_{i3}$}
  \put(147.71,57.00){\fontsize{11.38}{13.66}\selectfont $b_{i3}$}
  \put(175.48,57.00){\fontsize{11.38}{13.66}\selectfont $b'_{i3}$}
  \put(35.60,56.20){\fontsize{11.38}{13.66}\selectfont $b_{i1}$}
  \put(59.41,56.20){\fontsize{11.38}{13.66}\selectfont $b'_{i1}$}
  \put(115.36,57.00){\fontsize{11.38}{13.66}\selectfont $b'_{i2}$}
  \put(91.55,57.00){\fontsize{11.38}{13.66}\selectfont $b_{i2}$}
  \put(51.02,8.12){\fontsize{11.38}{13.66}\selectfont $w'_{i1}$}
  \put(166.10,8.12){\fontsize{11.38}{13.66}\selectfont $w'_{i3}$}
  \put(138.32,8.12){\fontsize{11.38}{13.66}\selectfont $w_{i3}$}
  \put(107.97,8.12){\fontsize{11.38}{13.66}\selectfont $w'_{i2}$}
  \put(80.19,8.12){\fontsize{11.38}{13.66}\selectfont $w_{i2}$}
  \put(240.37,105.61){\fontsize{11.38}{13.66}\selectfont $u_{j1}$}
  \put(235.60,76.04){\fontsize{11.38}{13.66}\selectfont $a_{j1}$}
  \put(265.17,138.74){\fontsize{11.38}{13.66}\selectfont $v_{j1}$}
  \put(276.08,104.42){\fontsize{11.38}{13.66}\selectfont $u'_{j1}$}
  \put(259.41,76.04){\fontsize{11.38}{13.66}\selectfont $a'_{j1}$}
  \put(281.64,56.20){\fontsize{11.38}{13.66}\selectfont $b'_{j1}$}
  \put(257.83,56.20){\fontsize{11.38}{13.66}\selectfont $b_{j1}$}
  \end{picture}%
}
\caption{The graph $G$ constructed from an instance of {\sc $3$-Set Packing-$2$}.
	Here we show the set gadget for $C_i = \{w_{i1}, w_{i2}, w_{i3}\}$, in which there are $21$ private vertices interconnected by the solid edges.
	The three involved elements are $w_{i1}, w_{i2}, w_{i3}$, each of which is associated with an element gadget where the edge is also solid.
	The dashed edges connect element vertices and private vertices.
	The element $w_{i2}$ is in another set $C_j$, here shown $w_{i2} = w_{j1}$ and only a third of the set gadget for $C_j$.\label{fig03}}
\end{figure}

It is NP-hard to approximate {\sc $3$-Set Packing-$2$} within a factor of $\frac {95}{94}$~\cite{CC06}.
By Theorem~19 of~\cite{CC06}, this hardness result holds even when each set has size exactly $3$ and each element appears in exactly two sets.
We construct a graph $G$ from such an instance of {\sc $3$-Set Packing-$2$} as follows
(see Figure~\ref{fig03} for an illustration):
\begin{itemize}
\parskip=0pt
\item (Element gadgets)
	For each element $w_j$ of $U$, create two {\em element} vertices $w_j$ and $w'_j$ and an edge $(w_j, w'_j)$ in $G$. 
\item (Set gadgets)
	For every set $C_i = \{w_{i1}, w_{i2}, w_{i3}\} \in \mcC$, create $21$ {\em private} vertices and seven triangles on them, as follows.
	There are three private vertices $v_{i1}, v_{i2}, v_{i3}$ and a triangle on them;
	for each $\ell \in \{1, 2, 3\}$, there are $3$ private vertices $u_{i\ell}, a_{i\ell}, b_{i\ell}$ and a triangle on them,
	and $3$ private vertices $u'_{i\ell}, a'_{i\ell}, b'_{i\ell}$ and a triangle on them.
	For each $\ell \in \{1, 2, 3\}$, there is a triangle on the vertices $v_{i\ell}, u_{i\ell}, u'_{i\ell}$.

	Additionally, between element vertices and private vertices, for each $\ell \in \{1, 2, 3\}$,
	add four edges $w_{i\ell} a_{i\ell}$, $w_{i\ell} b_{i\ell}$, $w'_{i\ell} a'_{i\ell}$, and $w'_{i\ell} b'_{i\ell}$.
	See Figure~\ref{fig03} for an illustration.
\item
	For ease of presentation, associated with $C_i$, we use the following terminology and notation:
	\begin{itemize}
	\parskip=0pt
	\item
		Core vertices $	V_i = \{v_{i1}, v_{i2}, v_{i3}\}$.
	\item
		Middle vertices $U_i = \{u_{i\ell}, u'_{i\ell} \mid \ell = 1, 2, 3\}$.
	\item
		Interface vertices $	A_i = \{a_{i\ell}, b_{i\ell}, a'_{i\ell}, b'_{i\ell} \mid \ell = 1, 2, 3\}$.
	\end{itemize}
\end{itemize}

Let $m = |\mcC|$.
One can check that $|U| = \frac 32 m$.
The constructed graph $G$ contains 1)~$3m$ element vertices each of degree $5$,
2)~$3m$ core vertices and $6m$ middle vertices, each of degree $4$, and
3)~$12m$ interface vertices each of degree $3$.

In the next several lemmas, we characterize the properties of feasible partitions for the constructed graph $G$,
and then use them to define a {\em canonical} partition.
For ease of presentation, throughout Lemmas~\ref{lemma08}--\ref{lemma15} and their proofs the Nash social welfare ($NSW$) of a partition $\mcP$ is taken as
the product of the utilities of all the vertices;
for the purpose of comparing $NSW$ values, we note that it is equivalent to its $|V|$-th root since $x^{\frac 1{|V|}}$ is a strictly increasing function.
Given a connected graph of order at least $2$, a {\em leaf} is a vertex of degree $1$ in the graph.

\begin{lemma}
\label{lemma08}
For a coalition $P$ in a partition $\mcP$, if $G[P]$ is not a star but contains leaves,
then $P$ can be refined into two or more subsets such that the achieved partition has the same or greater NSW.
\end{lemma}
\begin{proof}
Let $v$ be a leaf in $G[P]$, and its unique neighbor is $u_0$.
Among the other $\deg_{G[P]}(u_0) - 1$ neighbors of $u_0$, assume $k \ge 1$ of them have degree at least $2$ and denote them $u_1, \ldots, u_k$.
Note that we have $5 \ge \deg_{G[P]}(u_0) \ge k + 1$ and $|P| \ge \deg_{G[P]}(u_0) + 1$.
In the special case where $k = 1$, $u_1$ is adjacent to at least one other vertex which is not adjacent to $u_0$, and thus $|P| \ge \deg_{G[P]}(u_0) + 2$.

In the case where $k \le 3$, or the case where $k = 4$ and $|P| \ge 8$,
we divide $P$ into two subsets $P_1$ to contain $u_0$ and all its degree-$1$ neighbors (including $v$) and $P_2$ to contain all the remaining vertices.
Here and below, if $G[P_2]$ is disconnected, we can further divide $P_2$ into its connected components without decreasing the NSW.
It follows that
\[
|P_1| = \deg_{G[P]}(u_0) - k + 1, \mbox{ and } |P_2| = |P| - \deg_{G[P]}(u_0) + k - 1.
\]
Let $S = P \setminus N_{G[P]}[u_0]$.
One can calculate
\[
NSW(P) = \frac {\prod_{v\in S}\deg_{G[P]}(v) \cdot \prod_{i=0}^k \deg_{G[P]}(u_i)}{|P|^{|P|}}, \mbox{ and}
\]
\[
NSW(P_1) \cdot NSW(P_2) = \frac {\deg_{G[P]}(u_0) - k}{{|P_1|}^{|P_1|}} \cdot \frac {\prod_{v\in S} \deg_{G[P]}(v) \cdot \prod_{i=1}^k (\deg_{G[P]}(u_i) - 1)}{{|P_2|}^{|P_2|}}.
\]
Since $\prod_{i=1}^k \frac {\deg_{G[P]}(u_i)}{\deg_{G[P]}(u_i) - 1} \le 2^k$, it suffices to verify that
\begin{equation}
\label{eq03}
\frac {\deg_{G[P]}(u_0) \cdot 2^k}{|P|^{|P|}} \le \frac {\deg_{G[P]}(u_0) - k}{|P_1|^{|P_1|}|P_2|^{|P_2|}}.
\end{equation}

Using $\deg_{G[P]}(u_0) \le 5$, $k \le \deg_{G[P]}(u_0) - 1$, and
\[
|P| \ge \deg_{G[P]}(u_0) + 1
\]
(and when $k = 1$, $|P| \ge \deg_{G[P]}(u_0) + 1$),
we can enumerate a total of $10$ cases as listed in Table~\ref{tab01}.
When $\deg_{G[P]}(u_0) = 4$ and $|P| = 5$, the four neighbors of $u_0$ induce a matching and possibly isolated vertices, and thus $k \ne 3$.
A direct verification shows that the inequality Eq.~(\ref{eq03}) fails only for the last case where $|P| = 6, 7$.

\begin{table}[ht]
\caption{A total of $10$ cases for the triple $(\deg_{G[P]}(u_0), k, \mbox{lower bound on } |P|)$,
	for all but the last of which Eq.~(\ref{eq03}) holds,
	and for the last of which Eq.~(\ref{eq03}) holds if $|P| \ge 8$.\label{tab01}}
\centering
\begin{tabular}{ccc}
$\deg_{G[P]}(u_0)$ & $k$ & lower bound on $|P|$\\
\hline
\hline
2 & 1 & 3 \\
3 & 1 & 4 \\
3 & 2 & 4 \\
4 & 1 & 5 \\
4 & 2 & 5 \\
4 & 3 & 6 \\
5 & 1 & 6 \\
5 & 2 & 6 \\
5 & 3 & 6 \\
5 & 4 & 6 
\end{tabular}
\end{table}

Consider separately the case where $\deg_{G[P]}(u_0) = 5$, $k = 4$, and $6 \le |P| \le 7$.
In this case, the two vertices $u_0$ and $v$ form a subset,
and the other four or five vertices are divided into two subsets of sizes $2$ or $3$ so that the induced subgraph is an edge or a triangle.
These three subsets give rise to a greater NSW than $P$.
This proves the lemma.
\end{proof}

Given a connected graph of order at least $2$, a {\em bridge} is an edge such that removing it disconnects the graph.

\begin{lemma}
\label{lemma09}
For a coalition $P$ in a partition $\mcP$, if $G[P]$ is not a star but contains bridges,
then $P$ can be refined into two or more subsets such that the achieved partition has the same or greater NSW.
\end{lemma}
\begin{proof}
By Lemma~\ref{lemma08} we assume $G[P]$ does not contain any leaf, and let $u_1u_2$ denote the bridge.
Let $P_1$ and $P_2$ denote the vertex sets of the two connected components of $G[P] \setminus \{u_1u_2\}$, with $u_1 \in P_1$ and $u_2 \in P_2$.
It follows that $|P_1| \ge 3$ and $|P_2| \ge 3$.

Let $S_i = P_i \setminus \{u_i\}$ for $i = 1, 2$.
One can calculate
\[
NSW(P) = \frac {\deg_{G[P]}(u_1) \cdot \deg_{G[P]}(u_2) \cdot \prod_{v \in S_1 \cup S_2} \deg_{G[P]}(v)}{{(|P|)}^{(|P|)}}, \mbox{ and}
\]
\[
NSW(P_i) = \frac {(\deg_{G[P]}(u_i) - 1) \cdot \prod_{v \in S_i} \deg_{G[P]}(v)}{{|P_i|}^{|P_i|}}, \ i = 1, 2.
\]
Thus,
\begin{equation}
\label{eq04}
\frac {NSW(P_1) \cdot NSW(P_2)}{NSW(P)} = \frac {(\deg_{G[P]}(u_1)-1)(\deg_{G[P]}(u_2)-1)}{\deg_{G[P]}(u_1) \cdot \deg_{G[P]}(u_2)} \cdot R \ge \frac 14 R,
\end{equation}
where $R = \frac {(|P|)^{|P|}}{|P_1|^{|P_1|} \cdot |P_2|^{|P_2|}}$.
Since the function 
\[
f(|P_1|)=\ln R
 = |P| \ln|P| - |P_1| \ln |P_1| - (|P| - |P_1|) \ln (|P| - |P_1|)
\]
is strictly increasing in $[3, |P|/2]$ and strictly decreasing in $[|P|/2,\allowbreak |P| - 3]$ (since $f'(|P_1|) = \ln (|P| - |P_1|) - \ln |P_1|$),
its minimum value is achieved at $|P_1| = 3$;
and subsequently the minimum value of the minimum (as a function in $|P|$) is achieved at $|P| = 6$, i.e., $\ln R \ge 6 \ln 2$.
Therefore, $R \ge 64$ and Eq.~(\ref{eq04}) becomes
\[
\frac {NSW(P_1) \cdot NSW(P_2)}{NSW(P)} \ge \frac 14 R \ge \frac 14 \cdot 64 = 16 > 1.
\]
This proves the lemma.
\end{proof}

Given a connected graph of order at least $3$, a {\em cut-vertex} is a vertex such that removing it and its incident edges disconnects the graph.

\begin{lemma}
\label{lemma10}
For a coalition $P$ in a partition $\mcP$, if $G[P]$ is not a star but contains cut-vertices,
then $P$ can be refined into two or more subsets such that the achieved partition has the same or greater NSW.
\end{lemma}
\begin{proof}
By Lemmas~\ref{lemma08} and \ref{lemma09} we assume $G[P]$ does not contain any leaf or bridge, and let $u_0$ denote the cut-vertex.
One sees that in each connected component of $G[P \setminus \{u_0\}]$, at least two vertices are adjacent to $u_0$.
It follows from $\deg_{G[P]}(u_0) \le 5$ that $G[P \setminus \{u_0\}]$ has exactly two connected components.
Let $P_1$ be the vertex set consisting of $u_0$ and the vertices in the smaller connected component of $G[P \setminus \{u_0\}]$,
and $P_2$ be the vertex set of the other connected component.
It follows that $|P_1| \ge 3$, $|P_2| \ge 2$, and $|P_1| \le |P_2| + 1$.
The neighbors of $u_0$ in $P_2$ are denoted as $u_1, \ldots, u_k$, where $2 \le k \le 3$.
Let
\[
S_1 = P_1 \setminus \{u_0\}, \mbox{ and } S_2 = P_2 \setminus \{u_1, \ldots, u_k\}.
\]
One can calculate
\[
NSW(P) = \frac {\prod_{v\in S_1 \cup S_2} \deg_{G[P]}(v) \prod_{i=0}^k \deg_{G[P]}(u_i)}{|P|^{|P|}},
\]
\[
NSW(P_1) = \frac {(\deg_{G[P]}(u_0) - k) \cdot \prod_{v\in S_1} \deg_{G[P]}(v)}{{|P_1|}^{|P_1|}}, \mbox{ and}
\]
\[
NSW(P_2) = \frac {\prod_{i=1}^k (\deg_{G[P]}(u_i) - 1) \cdot \prod_{v\in S_2} \deg_{G[P]}(v)}{{|P_2|}^{|P_2|}}.
\]

Observe that $(\deg_{G[P]}(u_0), k)$ has only three possible values $(4, 2)$, $(5, 2)$ and $(5, 3)$,
among which we prove for the last while the other two can be similarly and slightly easily proved.
In this case,
\begin{equation}
\label{eq05}
\frac {NSW(P_1) \cdot NSW(P_2)}{NSW(P)} = \frac 25 \cdot \prod_{i=1}^3 \frac{\deg_{G[P]}(u_i) - 1}{\deg_{G[P]}(u_i)} \cdot R,
\end{equation}
where $R = \frac {|P|^{|P|}}{|P_1|^{|P_1|}|P_2|^{|P_2|}}$.
As in the proof of Lemma~\ref{lemma09}, the function $f(|P_1|) = \ln R$ achieves its minimum value at $|P_1| = 3$,
and subsequently the minimum value of the minimum (as a function in $|P|$) is achieved at $|P| = 5$.
Therefore, $R \ge \frac {5^5}{3^3 \cdot 2^2}$, and consequently Eq.~(\ref{eq05}) becomes
\[
\frac {NSW(P_1)\cdot NSW(P_2)}{NSW(P)} \ge \frac 25 \cdot \left(\frac 12\right)^3 \cdot \frac {5^5}{3^3 \cdot 2^2} = \frac {625}{432} > 1.
\]
This proves the lemma.
\end{proof}

We note that the constructed graph $G$ does not contain any $4$-clique.

\begin{lemma}
\label{lemma11}
For a coalition $P$ in a partition $\mcP$, if $|P| \ge 5$ and $G[P]$ contains a diamond,
then $P$ can be refined into two or more subsets such that the achieved partition has the same or greater NSW.
\end{lemma}
\begin{proof}
In the constructed graph $G$, one sees that a diamond is on $\{u_{i\ell}, a_{i\ell}, b_{i\ell}, w_{i\ell}\}$ or $\{u'_{i\ell}, a'_{i\ell}, b'_{i\ell}, w'_{i\ell}\}$.
Recall that $G[P]$ is connected.
If $5 \le |P| \le 7$, then $G[P]$ contains either a leaf, or a bridge, or a cut-vertex, and thus by Lemmas~\ref{lemma08}--\ref{lemma10} $P$ can be refined accordingly.
Without a cut-vertex, a path must join the two degree-$2$ vertices of the diamond with its internal vertices outside the diamond.
For $|P|\le 7$, the only such path, up to symmetry, is $u_{i\ell},u'_{i\ell},a'_{i\ell},w'_{i\ell},w_{i\ell}$, leaving $b'_{i\ell}$ outside $P$ with all its neighbors in $P$.

Consider below $|P| \ge 8$ and we let $P_1$ be the vertex set of the diamond denoted as $D$ and $P_2$ be the set of the remaining vertices.
We thus have $|P_1| = 4$ and $|P_2| \ge 4$.
By Lemma~\ref{lemma08}, we may assume that $G[P]$ has no leaf.
Let $u_1, \ldots, u_k$ be the vertices in $P_2$ each is adjacent to some vertex of $P_1$.
From the construction each $u_i$ is adjacent to exactly one degree-$2$ vertex of the diamond $D$.
Let $x$ and $y$ denote the numbers of such vertices adjacent to these two degree-$2$ vertices of $D$, respectively, and thus $0 \le x, y \le 3$ and $x + y = k \le 5$.
Let $S = P \setminus (P_1 \cup N_{G[P]}(P_1))$.
One can calculate
\[
NSW(P) = \frac {3^2 \cdot (2+x) \cdot (2+y) \cdot \prod_{i=1}^k \deg_{G[P]}(u_i) \cdot \prod_{v\in S} \deg_{G[P]}(v)}{|P|^{|P|}}, \mbox{ and}
\]
\[
NSW(P_1) \cdot NSW(P_2) = \frac {3^2 2^2}{4^4} \cdot \frac {\prod_{i=1}^k (\deg_{G[P]}(u_i) - 1) \cdot \prod_{v\in S} \deg_{G[P]}(v)}{(|P|- 4)^{|P|- 4}}.
\]
Therefore,
\begin{align*}
\frac {NSW(P_1) \cdot NSW(P_2)}{NSW(P)} &= \frac 1{64(2+x)(2+y)} \cdot \prod_{i=1}^k \frac{\deg_{G[P]}(u_i) - 1}{\deg_{G[P]}(u_i)} \cdot \frac {|P|^{|P|}}{(|P| - 4)^{|P| - 4}}\\
	&\ge \frac 1{64(2+2)(2+3)} \cdot \left(\frac 12 \right)^5 \cdot \frac {|P|^{|P|}}{(|P| - 4)^{|P| - 4}}\\
	&> \frac {4^4}{8^8} \cdot \frac {|P|^{|P|}}{(|P| - 4)^{|P| - 4}}\\
	&\ge 1.
\end{align*}
This proves the lemma.
\end{proof}

\begin{corollary}
\label{coro01}
Any partition $\mcP$ of the constructed graph $G$ can be transformed in linear time, without decreasing its NSW,
into a partition in which every coalition induces a star, a triangle, or a diamond.
\end{corollary}
\begin{proof}
Let $P$ be a coalition in $\mcP$, and assume $G[P]$ is not a star or diamond.
Consider first $|P| \ge 5$.
By Lemmas~\ref{lemma08}--\ref{lemma11}, we assume $G[P]$ does not contain any leaf, bridge, cut-vertex, or diamond.
If $G[P]$ contains a triangle, then the triangle lies inside a set gadget.
Since no coalition of $\mcP$ should be a singleton, $P$ cannot contain both a middle vertex and an element vertex;
consequently, at least one vertex of $P$ is a cut-vertex, a contradiction.
Indeed, up to symmetry, a shortest path between the two types in $G[P]$ would be $u_{i\ell},a_{i\ell},w_{i\ell}$.
This would give a diamond if $b_{i\ell} \in P$ and leave $b_{i\ell}$ with no neighbor outside $P$ otherwise.
If $G[P]$ does not contain any triangle, for the same reason $P$ cannot contain both a middle vertex and an element vertex,
resulting in a contradiction to the non-existence of any leaf, bridge, or cut-vertex.

The remaining case where $|P| \le 4$ can be directly inspected after applying Lemmas~\ref{lemma08}--\ref{lemma10} to see that $G[P]$ is a triangle.
\end{proof}

\begin{lemma}
\label{lemma12}
Any partition $\mcP$ of the constructed graph $G$, if needed, can be transformed in linear time, without decreasing its NSW,
into a partition in which each coalition induces a $1$-star or a triangle and each $1$-star containing an element vertex pairs the two vertices of that element.
If a revision is necessary and leaves the NSW unchanged, it increases the number of such element pairs.
\end{lemma}
\begin{proof}
By Corollary~\ref{coro01}, we may assume that each coalition $P \in \mcP$ induces a star, a triangle, or a diamond.
One sees that a star is a $3^-$-star, since otherwise $G[P]$ would contain a triangle.
We distinguish the three cases where $G[P]$ is a $3$-star, a $2$-star, and a diamond, in this order.
Recall that no coalition of $\mcP$ should be a singleton.

When $G[P]$ is a $3$-star, the star is centered at an element vertex say $w_{i1}$ and
its three satellites are $w'_{i1}$ and two interface vertices from the two distinct set gadgets, respectively.
Without loss of generality, assume $a_{i1}$ is a satellite of $G[P]$, and $b_{i1}$ is in another part $P'$ and thus $b_{i1}$ is a leaf in $G[P']$.
If $G[P']$ is a $2$-star or a $3$-star, then we remove $a_{i1}$ and $b_{i1}$ from $P$ and $P'$, respectively, and form them into a new $1$-star coalition.
If $G[P']$ is a $1$-star, then we remove $a_{i1}$ from $P$ and add it to $P'$, resulting in a $2$-star and a triangle.
Either way another partition with a larger NSW is achieved.

When $G[P]$ is a $2$-star, the argument in the last paragraph applies if the star is centered at an element vertex.
If an interface vertex $a_{i1}$ is the center, its satellites must be $u_{i1},w_{i1}$, leaving $b_{i1}$ with no neighbor outside $P$.
For a middle center $u_{i1}$, assume by symmetry that $a_{i1}$ is a satellite. Then $w_{i1}$ is the only neighbor of $b_{i1}$ outside $P$, so the preceding exchanges apply.
Assume the star is centered at a core vertex $v_{i1}$, and $u_{i1}$ is a satellite.
It follows that $u'_{i1} \notin P$ and the two interface vertices $a_{i1}$ and $b_{i1}$ are in the same coalition $P'$.
One sees that $G[P']$ is either a $1$-star or a triangle;
moving $u_{i1}$ from $P$ to $P'$ increases the NSW value.

When $G[P]$ is a diamond, suppose $P = \{u_{i1}, a_{i1}, b_{i1}, w_{i1}\}$.
If $w'_{i1}$ is in a $1$-star with $a'_{i1}$ (respectively, $b'_{i1}$), then $b'_{i1}$ (respectively, $a'_{i1}$) and $u'_{i1}$ would form a $1$-star.
Subsequently, these two $1$-stars can merge into a diamond to increase the NSW value,
and furthermore these two diamonds can be replaced by two triangles and one $1$-star to further increase the NSW value.
For the same reason, $w'_{i1}$ is not part of a diamond on $\{u'_{i1}, a'_{i1}, b'_{i1}, w'_{i1}\}$, and thus if its coalition meets the set gadget for $C_i$,
it is in a triangle on $\{w'_{i1}, a'_{i1}, b'_{i1}\}$.
It follows that the two vertices $v_{i1}$ and $u'_{i1}$ form a $1$-star.
This $1$-star and the diamond $G[P]$ can then be replaced by two triangles to increase the NSW value.
In the remaining case, $w'_{i1}$ is involved in a coalition containing vertices from the other set gadget for $C_j$.
That is, $w_{i1}$ and $w_{j1}$ are the same vertex, so are $w'_{i1}$ and $w'_{j1}$.
If $a_{j1}$ and $b_{j1}$ form a $1$-star, moving $w_{i1}$ from $P$ to this $1$-star replaces the diamond and the $1$-star by two triangles and increases the NSW.
Otherwise, the three vertices $u_{j1}, a_{j1}, b_{j1}$ form a triangle, and thus we can move $w_{i1}$ from $P$ to join them to form a diamond,
and then the above argument can be applied to the set gadget for $C_j$ to derive the same conclusions.

Finally, suppose an element vertex $w$ is paired with an interface vertex $a$. The other interface vertex $b$ must be paired with the middle vertex $u$.
Form the triangle on $u,a,b$ and pair $w$ with $w'$. If $w'$ was in a triangle, pair its two interface vertices, preserving the number of triangles.
If $w'$ was paired with an interface vertex, form the corresponding triangle on its middle and interface vertices, gaining two triangles in total.
Repeat for each such $w$. Each exchange adds an element pair and preserves all existing pairs, and all preceding refinements strictly increase the NSW whenever used.
This proves the lemma.
\end{proof}

\begin{figure*}[t]
\centering
\includegraphics[width=1\textwidth]{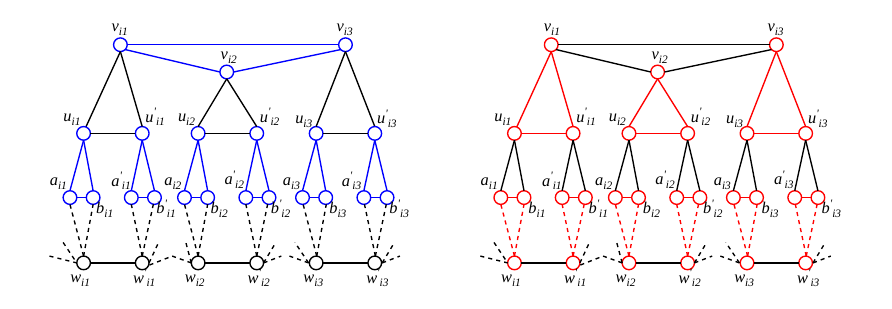}
\caption{Two possible arrangements of the $21$ private vertices in the set gadget for $C_i = \{w_{i1}, w_{i2}, w_{i3}\}$.
	Left: The $21$ private vertices form seven triangle-coalitions, shown in blue.
	Right: Together with the six adjacent element vertices, they form nine triangle-coalitions, shown in red.\label{fig04}}
\end{figure*}

\begin{lemma}
\label{lemma13}
Given a partition $\mcP$ for the constructed graph $G$ satisfying the properties established in \Cref{lemma12},
if the two element vertices constructed for an element are in triangle-coalitions formed in distinct set gadgets,
it can be transformed in linear time into another partition with either a greater NSW, or the same NSW but with one more $1$-star formed by two element vertices of the same element.
\end{lemma}
\begin{proof}
Assume the element is $w \in C_i \cap C_k$, that the two element vertices are $w = w_{i1} = w_{k1}$ and $w' = w'_{i1} = w'_{k1}$,
and that the two triangle-coalitions in $\mcP$ are $\{a_{i1}, b_{i1}, w\}$ and $\{a'_{k1}, b'_{k1}, w'\}$.
By Lemma~\ref{lemma12}, we also assume $G[P]$ is either a $1$-star or a triangle for every coalition $P \in \mcP$.

We conclude that between $\{v_{i1}, u_{i1}\}$ and $\{a'_{i1}, b'_{i1}\}$, one induces a $1$-star,
while the other together with $u'_{i1}$ induces a triangle or a $1$-star excluding $v_{i1}$.
The same conclusion holds for the pairs $\{v_{k1}, u'_{k1}\}$ and $\{a_{k1}, b_{k1}\}$, and the vertex $u_{k1}$ in the other set gadget.
That is, among these $4$ pairs, there are two, three, or four $1$-stars. 

If no other element vertex is in a triangle-coalition formed in these two set gadgets,
then we can locally revise the partition within these two set gadgets,
so that the private vertices in each of the two set gadgets form seven triangle-coalitions, as illustrated on the left of Figure~\ref{fig04},
and the two element vertices $w$ and $w'$ form a $1$-star coalition.
This gives rise to a larger NSW value.

If there exists another element of $C_i$ or $C_k$ whose two element vertices are in two triangle-coalitions formed in two distinct set gadgets,
assume without loss of generality that this element is $w_{i2}$ and that $\{a_{i2}, b_{i2}, w_{i2}\}$ is a triangle-coalition in the set gadget for $C_i$.
Move $w_{i1}$ and $w_{i2}$ to the positions containing $w'_{i1}$ and $w'_{i2}$, respectively. At each receiving position, form the two triangles on the element and interface vertices.
Pair the middle vertices, or form a triangle with their core vertex if it was grouped with either of them. This gains one triangle per receiving position.
In $C_i$, form the four triangles on the middle and interface vertices and group $v_{i1},v_{i2}$ together, including $v_{i3}$ if it was grouped with another core vertex.
The two positions in $C_i$ previously contained at most four triangles, and any triangle on the core vertices is preserved.
This gives rise to a larger NSW value.

If there exists another element whose two element vertices are in two triangle-coalitions formed in the set gadget for $C_i$,
then, assuming without loss of generality that this element is $w_{i2}$,
the two triangle-coalitions in $\mcP$ are $\{a_{i2}, b_{i2}, w_{i2}\}$ and $\{a'_{i2}, b'_{i2}, w'_{i2}\}$.
If $u_{i2}$ and $u'_{i2}$ form a $1$-star coalition,
then we locally revise the partition on these eight vertices to still have $2$ triangles but $w_{i2}$ and $w'_{i2}$ form a $1$-star coalition.
That is, we preserve the same NSW value but add one $1$-star formed by these two element vertices.
If $\{u_{i2}, u'_{i2}, v_{i2}\}$ is a triangle-coalition,
then move $w_{i1}$ to the set gadget for $C_k$ as above, gaining one triangle there, and pair $w_{i2}$ with $w'_{i2}$.
Revise the two positions in $C_i$ as above. They previously contained at most five triangles and now contain four on the middle and interface vertices, with any core triangle preserved.
This way, either the NSW value is increased, or the NSW value remains the same but with an additional $1$-star formed by $w_{i2}$ and $w'_{i2}$.
This proves the lemma.
\end{proof}

\begin{lemma}
\label{lemma14}
Given a partition $\mcP$ for the constructed graph $G$ satisfying the properties established in \Cref{lemma12},
for each set gadget, its $21$ private vertices either form $7$ triangle-coalitions,
or together with the $6$ adjacent element vertices form $9$ triangle-coalitions (see Figure~\ref{fig04} for illustrations).
Otherwise, the partition can be transformed in linear time into another partition with either a greater NSW, or the same NSW but with more $1$-stars formed by pairs of element vertices.
\end{lemma}
\begin{proof}
Consider the set gadget for $C_i$.
From Lemma~\ref{lemma13}, for each $\ell = 1, 2, 3$,
either both or none of the two triangle-coalitions $\{w_{i\ell}, a_{i\ell}, b_{i\ell}\}$ and $\{w'_{i\ell}, a'_{i\ell}, b'_{i\ell}\}$ are present in $\mcP$.

If both triangle-coalitions are present in $\mcP$ for exactly one value of $\ell$, say $\ell = 1$ assuming without loss of generality
(that is, $\{w_{i1}, a_{i1}, b_{i1}\}$ and $\{w'_{i1}, a'_{i1}, b'_{i1}\}$ are present in $\mcP$),
then these $23$ vertices form at most seven triangle-coalitions,
and we revise the partition to have seven triangle-coalitions on the $21$ private vertices and one more $1$-star formed by the element vertices $w_{i1}$ and $w'_{i1}$.

If both triangle-coalitions are present in $\mcP$ for exactly two values of $\ell$, say $\ell = 1, 2$ assuming without loss of generality
(that is, $\{w_{i\ell}, a_{i\ell}, b_{i\ell}\}$ and $\{w'_{i\ell}, a'_{i\ell}, b'_{i\ell}\}$, $\ell = 1, 2$, are present in $\mcP$),
then these $25$ vertices also form at most seven triangle-coalitions, since eight would leave one vertex uncovered,
and we locally revise the partition within the set gadget to have its $21$ private vertices form $7$ triangle-coalitions
and two more $1$-stars formed by the element vertices $w_{i\ell}$ and $w'_{i\ell}$ for $\ell = 1, 2$.
For zero or three such positions, the corresponding triangles in Figure~\ref{fig04} cover all these vertices and increase the NSW if a $1$-star was present.
This proves the lemma.
\end{proof}

The next corollary is immediate.

\begin{corollary}
\label{coro02}
Given a partition $\mcP$ for the constructed graph $G$ in which every set gadget has one of the two forms in Lemma~\ref{lemma14},
a coalition containing a vertex in a set gadget is a triangle-coalition.
\end{corollary}

\begin{definition}[Canonical partition]
\label{def08}
A partition $\mcP$ of the constructed graph $G$ is {\em canonical} if every coalition induces either a $1$-star or a triangle,
and every coalition containing a private vertex of a set gadget induces a triangle.
\end{definition}

\begin{lemma}
\label{lemma15}
Any partition $\mcP$ of the constructed graph $G$, if needed, can be transformed in linear time into a canonical partition
either with a greater NSW value or with the same NSW value but more $1$-star-coalitions formed by pairs of element vertices.
\end{lemma}
\begin{proof}
The lemma follows from Lemmas~\ref{lemma08}--\ref{lemma14}.
Each local exchange involves only a constant number of vertices, and the total number of such exchanges is linear in $|V|$.
\end{proof}

We now resume the original meaning of $NSW$.

\begin{lemma}
\label{lemma16}
There is a packing of $\ell$ sets for the instance of {\sc $3$-Set Packing-$2$} if and only if
there is a canonical partition for the constructed graph achieving an NSW value of $2^{\frac 34} 3^{-\frac 78} (\frac 43)^{\frac {\ell}{4m}}$,
where $m$ is the number of given sets.
\end{lemma}
\begin{proof}
The three core vertices either form one triangle or each forms a triangle with its two middle vertices, forcing the corresponding arrangement in Figure~\ref{fig04}.
A set is in the packing if and only if the $21$ private vertices in the set gadget together with the $6$ adjacent element vertices form $9$ triangle-coalitions
(see Figure~\ref{fig04} for illustrations).
This way, a packing of $\ell$ sets one-to-one corresponds to
a canonical partition containing $9 \ell + 7 (m - \ell) = 7m + 2\ell$ triangle-coalitions and $\frac {3m}2 - 3 \ell$ $1$-star-coalitions.
Note that there are $24m$ vertices in the constructed graph.
One can calculate the NSW value of the canonical partition $\mcP$
\[
NSW(\mcP)
 = \left[\left((\frac 23)^3 \right)^{(7m + 2\ell)} \cdot \left((\frac 12)^2 \right)^{(\frac {3m}2 - 3 \ell)} \right]^{\frac 1{24m}}
 = 2^{\frac 34} 3^{(-\frac 78)} \left(\frac 43 \right)^{\frac {\ell}{4m}}.
\]
This proves the lemma.
\end{proof}

\begin{theorem}
\label{thm05}
It is NP-hard to approximate the {\sc Nash-FHG} problem on graphs with maximum degree $5$ within a factor of $1.000371$.
\end{theorem}
\begin{proof}
It is NP-hard to decide whether the optimal set packing contains more than $\frac {2\lambda + 14 - 2\epsilon}{4\lambda + 32} \cdot m$ sets or
fewer than $\frac {2\lambda + 13 + 2\epsilon}{4\lambda + 32} \cdot m$ sets, for any fixed $0 < \epsilon < \frac 14$ and some $0 < \lambda \le 40.4$~\cite[Theorem~19]{CC06}.
By Lemma~\ref{lemma16}, each additional set in the packing multiplies the NSW of the corresponding canonical partition by $(\frac 43)^{\frac 1{4m}}$.
Thus, by Lemma~\ref{lemma15} and the Taylor series expansion of $e^x$, a gap of $\frac {1 - 4\epsilon}{4\lambda + 32} \cdot m$ sets leads to an approximability gap of
\[
\left(\frac 43\right)^{\frac {1 - 4\epsilon}{16\lambda + 128}} > 1 + \frac {(1 - 4\epsilon)\ln \frac43}{16\lambda + 128} > 1 + \frac {0.9996\ln \frac43}{774.4} > 1.000371,
\]
using $\lambda \le 40.4$ and $0 < \epsilon < 10^{-4}$.
This proves the theorem.
\end{proof}

\section{An exact algorithm for subcubic {\sc min-FHG}}
We proved earlier the NP-hardness of {\sc min-FHG} on graphs with maximum degree $4$.
In this section, we present a polynomial-time exact algorithm for the problem when the input graph is subcubic.
We assume in the sequel $G$ is connected and subcubic.

\begin{corollary}
\label{coro03}
For {\sc min-FHG}, the {\sc GSP} algorithm (in Algorithm~\ref{algo1}) produces a solution with an ESW value of at least $\frac 14$.
\end{corollary}
\begin{proof}
Recall that on a subcubic graph {\sc GSP} produces a solution $\mcP$ containing $3^-$-stars, and thus its ESW is at least $\frac 14$.
\end{proof}

Corollary~\ref{coro03} states that the optimal ESW $OPT \ge \frac 14$,
and if $OPT = \frac 14$, then the {\sc GSP} algorithm has produced an optimal solution.
Meanwhile, for subcubic graphs, we always have $OPT \le \frac 34$,
and furthermore $OPT = \frac 34$ if and only if the input $G = (V, E)$ is a $4$-clique, where the partition consisting of a single coalition $V$ is optimal.
Thus we discuss below the case where $\frac 14 < OPT < \frac 34$.
We start by examining the structural properties of optimal solutions.
For ease of argument, we fix an optimal partition $\mcP^*$ that maximizes the number of coalitions for discussion.

\begin{definition}[Coalition utility]
\label{def09}
Given a coalition $P$ in a partition for the graph $G$, we extend the vertex utility function $\mu(\cdot)$ to define the utility of $P$ as $\mu(P) = \min_{v \in P} \mu(v)$.
\end{definition}

\begin{definition}[ESW-equivalence]
\label{def10}
Two coalitions $P_1$ and $P_2$ of the same size, i.e., $|P_1| = |P_2|$, are {\em ESW-equivalent}, if $\mu(P_1) = \mu(P_2)$.
\end{definition}

\begin{figure}[ht]
\centering\scalebox{0.9}{
  \setlength{\unitlength}{1bp}%
  \begin{picture}(225.93, 75.39)(0,0)
  \put(0,0){\includegraphics{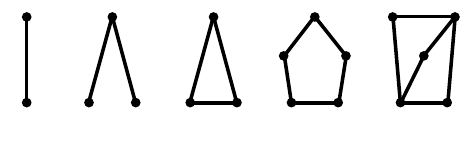}}
  \put(5.67,8.12){\fontsize{11.38}{13.66}\selectfont (a)}
  \put(46.79,8.12){\fontsize{11.38}{13.66}\selectfont (b)}
  \put(95.38,8.12){\fontsize{11.38}{13.66}\selectfont (c)}
  \put(143.97,8.12){\fontsize{11.38}{13.66}\selectfont (d)}
  \put(196.30,8.12){\fontsize{11.38}{13.66}\selectfont (e)}
  \end{picture}%
}
\caption{Five representative coalition structures under $ESW$-equivalence for an optimal partition $\mcP^*$ that
	maximizes the number of coalitions and satisfies $\frac 14 < ESW(\mcP^*) < \frac 34$.
	Their respective utilities are $\frac 12, \frac 13, \frac 23, \frac 25$ and $\frac 25$, respectively.\label{fig05}}
\end{figure}

\begin{lemma}
\label{lemma17}
Let $\mcP^* = \{P_1^*, P^*_2, \ldots, P_k^*\}$ be an optimal partition that maximizes the number of coalitions and has $\frac 14 < ESW(\mcP^*) < \frac 34$.
Then each $P^*_i \in \mcP^*$ is ESW-equivalent to one of the five coalitions shown in Figure~\ref{fig05},
and $ESW(\mcP^*) \in \{\frac 23, \frac 12, \frac 25, \frac 13\}$.
\end{lemma}
\begin{proof}
We examine the minimum degree of the vertices in $G[P_i^*]$, denoted as $\delta(G[P_i^*])$.
Recall that $|P^*_i| \ge 2$.

If $\delta(G[P_i^*]) = 1$, then $2 \le |P_i^*| \le 3$, and hence $G[P_i^*]$ is either a $1$-star or a $2$-star, shown as (a) and (b) in Figure~\ref{fig05}.

If $\delta(G[P_i^*]) = 2$, then $3 \le |P_i^*| \le 7$.
When $|P_i^*| = 3$, $G[P_i^*]$ is a triangle, shown as (c) in Figure~\ref{fig05}.
When $|P_i^*| = 4$, $G[P_i^*]$ can be replaced by two $1$-stars without changing its utility and thus we assume this case does not happen.
When $|P_i^*| = 5$, the minimum degree is $2$ and the maximum degree is at most $3$.
If $G[P_i^*]$ contains a $5$-cycle, then the coalition is ESW-equivalent to $C_5$.
Otherwise, it must contain a $4$-cycle, since two triangles sharing exactly one vertex would require a vertex of degree $4$.
The remaining vertex must be adjacent to two non-adjacent vertices of the $4$-cycle, since otherwise a $5$-cycle would exist.
Thus, $G[P_i^*]$ contains a spanning $K_{2,3}$, shown as (d) and (e) in Figure~\ref{fig05}.
When $|P_i^*| \in \{6, 7\}$, we apply the {\sc GSP} algorithm on $G[P_i^*]$ to generate a collection of stars.
One can check that they are all $2^-$-stars since the existence of a $3$-star would contradict $\delta(G[P_i^*]) = 2$.
Indeed, each of its three satellites would have a second neighbor in $G[P_i^*]$, which by Observation~\ref{obs02} must be the center of another $2^+$-star.
Since at most three vertices remain, there can be at most one such star, and its center can have at most one neighbor outside the star.
We then replace $G[P_i^*]$ by this solution which has an ESW value of at least $\frac 13$, and thus we assume this case does not happen.

If $\delta(G[P_i^*]) = 3$, i.e., $G[P_i^*]$ is a cubic graph, then $|P_i^*| \in \{6, 8, 10\}$ and $G[P^*_i]$ admits a perfect matching~\cite[Proposition~2.1]{HM18},
and thus $G[P_i^*]$ can be replaced by the corresponding $1$-stars.
Therefore, we also assume this case does not happen.
\end{proof}

\begin{corollary}
\label{coro04}
Let $G = (V, E)$ be a connected subcubic graph of order at least $5$.
Depending on the value of $OPT$, $G$ admits a perfect $\mcX$-packing for one of the following families, in which every graph $H$ has $\mu(H) := \frac {\delta(H)}{|V(H)|} \ge OPT$:
\begin{itemize}
\parskip=0pt
\item
	If $OPT = \frac 23$, then $\mcX = \{K_3\}$, i.e., $G$ admits a perfect triangle packing.
\item
	If $OPT = \frac 12$, then $\mcX = \{K_2, K_3\}$, i.e., $G$ admits a perfect $3^-$-clique packing.
\item
	If $OPT = \frac 25$, then $\mcX = \{K_{2,3}, C_5, K_2, K_3\}$ (see Figure~\ref{fig05}(d,e)).
\item
	If $OPT = \frac 13$, then $\mcX = \{S_1, S_2\}$, i.e., $G$ admits a perfect $2^-$-star packing.
\end{itemize}
\end{corollary}

\begin{theorem}
\label{thm06}
The {\sc min-FHG} problem on subcubic graphs is poly\-nomial-time solvable.
\end{theorem}
\begin{proof}
If $|V| \le 4$, an optimal partition can be found by exhaustive enumeration in constant time.
Henceforth, assume that $|V| \ge 5$.
We test for the following perfect packings in decreasing order of the corresponding ESW values.

When $OPT = \frac 23$, the existence of a perfect triangle-packing implies that every vertex lies in a unique triangle.
Therefore, repeatedly selecting triangles yields an optimal solution.
Indeed, two distinct triangles sharing a vertex must share an edge, since $G$ is subcubic.
The two endpoints of their common edge then have degree $3$, precluding a perfect triangle-packing unless the four vertices induce a $K_4$, which has already been excluded.

When $OPT = \frac 12$ or $\frac25$, we compute a maximum $\mcX$-packing.
Hell and Kirkpatrick~\cite{HK84} present a polynomial-time exact algorithm for the $\mcX$-packing problem,
when $\mcX = \{K_2, F_1, \cdots, F_k\}$ and each $F_i$ is {\em hypomatchable}.
A graph $F$ is hypomatchable if for every $v \in V(F)$, $F - v$ has a perfect matching.
In \Cref{lemma18} of Appendix~A, we show that this condition need only hold for vertices $v$ with $\deg_{F_i}(v) < \Delta(G)$.
Note~that $K_3$ and $C_5$ are hypomatchable, and deleting any vertex of degree~$2$ from~$K_{2,3}$ leaves a $K_{2,2}$, which has a perfect matching.

When $OPT = \frac 13$, Hell and Kirkpatrick~\cite{HKD86} present a polynomial-time exact algorithm for the $k^-$-star packing problem, for any fixed integer $k \ge 1$.

In the remaining case, by Corollary~\ref{coro03}, the {\sc GSP} algorithm produces an optimal solution.
This proves the theorem.
\end{proof}

\section{Conclusions}
We studied social welfare maximization in fractional hedonic games (FHGs) with symmetric and simple valuation functions.
While utilitarian social welfare maximization has been studied extensively in the literature,
this paper advances the study of egalitarian and Nash social welfare maximization, denoted as {\sc min-FHG} and {\sc Nash-FHG}, respectively,
from the perspectives of approximation algorithms and inapproximability.
We proposed a polynomial-time algorithm to compute a collection of stars that cover all vertices and
whose truncation to at most $i$ satellites per star is an optimal $i^-$-star packing for every $i \ge 1$.
We demonstrated that this star-packing approach enables the design of a $2$-approximation algorithm for {\sc min-FHG} and a $2$-approximation algorithm for {\sc Nash-FHG}.
These algorithmic contributions are complemented by inapproximability results for both problems;
specifically, we proved that {\sc min-FHG} on graphs of maximum degree $4$ cannot be approximated within any constant factor smaller than $\frac 43$, unless P $=$ NP,
and that {\sc Nash-FHG} on graphs of maximum degree $5$ is APX-hard, with an inapproximability bound of $1.000371$.
Finally, we presented a polynomial-time exact algorithm for {\sc min-FHG} on subcubic graphs.

Several directions for future work remain.
First, the approximability gap for {\sc min-FHG} should be closed, either by designing improved algorithms or by improving the current lower bound.
Second, the tractability of {\sc Nash-FHG} on graphs of maximum degree $4$ or $3$ remains an open question;
if these cases are NP-hard, it remains to be seen whether they are also APX-hard.
Ultimately, research should revisit the most general setting in which agent utility is defined by a set function, perhaps exploring specific classes such as submodular functions.

\section*{Declarations}
\paragraph*{Data availability.}
None.

\paragraph*{Interests.}
The authors declare that they have no known competing financial interests or personal relationships that could have appeared to influence the work reported in this paper.
%

\paragraph*{Declaration of generative AI and AI-assisted technologies.}
During the manuscript preparation process, the authors used OpenAI ChatGPT and Codex to assist with grammatical corrections, typographical proofreading,
and improvements in language clarity and readability.
The authors subsequently reviewed and edited the manuscript as necessary and take full responsibility for its content.



\newpage
\appendix
\section{An extension of the packing algorithm of Hell and Kirkpatrick}
Let $G = (V, E)$ be a graph and $\mcX = \{K_2, F_1, \ldots, F_k\}$ a fixed finite family of graphs.
An $\mcX$-packing $\mcP$ in $G$ consists of vertex-disjoint copies of graphs in $\mcX$.
It is maximum if it covers as many vertices of $V$ as possible.
We first restate Proposition~2 of Hell and Kirkpatrick~\cite{HK84} and present their proof using our notation.

\paragraph*{Augmenting configurations.}
Suppose each $F_i$ is hypomatchable, i.e., $F_i - x$ has a perfect matching for every $x \in V(F_i)$.
Let $M$ consist of the $K_2$-components of $\mcP$.
The remaining components of $\mcP$ are of odd order.
An alternating path alternates between edges in $M$ and edges outside $M$, and may have length zero.
\begin{enumerate}
\parskip=0pt
\item[(a)]{\em Path.}
	An alternating path joins two distinct uncovered vertices.
	Switching along the path covers both vertices.
\item[(b)]{\em Tail.}
	An alternating path joins an uncovered vertex to a vertex $x$ of an odd component $F$ of $\mcP$.
	We remove $F$, switch along the path and take a perfect matching of $F - x$.
\item[(c)]{\em Kite.}
	An alternating path from an uncovered vertex ends at a vertex $v$ of a copy $F$ of some $F_i$, with its last edge in $M$ unless the path has length zero.
	The vertices of $F - v$ are paired by vertex-disjoint alternating paths, disjoint also from the first path, each starting and ending with edges in $M$.
	Switching along all these paths frees the vertices of $F$, allowing us to add $F$ to $\mcP$.
\end{enumerate}

\begin{proposition}
\label{prop01}
If each $F_i$ is hypomatchable, then an $\mcX$-packing of $G$ is maximum if and only if it admits no augmenting path, tail or kite.
\end{proposition}
\begin{proof}
Each of (a)--(c) increases the number of covered vertices.
Conversely, suppose that $G$ is a graph of minimum order admitting a non-maximum packing $\mcP$ with none of (a)--(c).
Among all packings covering more vertices than $\mcP$, choose $\mcP^*$ with the fewest odd components.
Superimpose $M$ and the matching $M^*$ formed by the $K_2$-components of $\mcP^*$.
This gives vertex-disjoint alternating paths and cycles, counting common edges twice and isolated vertices as paths of length zero.

No path in the superposition joins an odd component of $\mcP^*$ to a vertex uncovered by $\mcP^*$ or to another odd component of $\mcP^*$.
Such a path would start and end with $M$-edges.
Switching $M^*$ along it and matching the remaining vertices of each affected odd component would cover at least as many vertices with fewer odd components, a contradiction.
A nontrivial path in the superposition joining two vertices of the same odd component $F$ of $\mcP^*$ is called a {\em bridge} of $F$.
Each bridge starts and ends with $M$-edges and pairs its endpoints.

Let $v$ be a vertex covered by $\mcP^*$ but not by $\mcP$.

{\em Case 1. $v$ is covered by an edge $vw$ of $M^*$.}
In the absence of (a) and (b), $w$ must be covered by an edge $wu$ of $M$.
Delete $v$ and $w$ from $G$.
The packings $\mcP^* \setminus \{vw\}$ and $\mcP \setminus \{wu\}$ each lose two covered vertices, so the former still covers more vertices than the latter.
By the minimality of $G$, the latter admits an augmenting configuration.
If it uses $u$, now an uncovered endpoint, we prefix the path starting at $u$ with $v,w$.
In either case we obtain an augmenting configuration of $\mcP$, a contradiction.

{\em Case 2. $v$ is covered by an odd component $F$ of $\mcP^*$.}
If all vertices of $F - v$ belong to bridges of $F$, these bridges and the path of length zero at $v$ form an augmenting kite.
Otherwise, since $F - v$ has even order and each bridge pairs two vertices, at least two vertices of $F - v$ are unpaired.

Choose an unpaired vertex $x$ of $F - v$.
By hypomatchability, $F - x$ has a perfect matching.
On the same vertices take a second matching consisting of the pairs of endpoints of the bridges of $F$.
These pairs need not be edges of $G$.
In the symmetric difference of the two matchings, the path starting at $v$ ends at another unpaired vertex $w$.
Replacing each pair on this path by its bridge gives an alternating path from $v$ to $w$ starting and ending with edges outside $M$,
since every edge of $M$ with both endpoints in $V(F)$ is itself a bridge.

Finally, follow the path from $w$ in the superposition, possibly of length zero.
It is disjoint from the bridges used above and cannot return to $F$ since $w$ is unpaired.
By the choice of $\mcP^*$, it cannot reach a vertex uncovered by $\mcP^*$ or another odd component of $\mcP^*$.
It therefore ends at a vertex not covered by $M$.
Since its first edge, if any, belongs to $M$, appending it to the path from $v$ to $w$ gives (a) or (b), a contradiction.
\end{proof}

The algorithm of Hell and Kirkpatrick~\cite{HK84} starts with a maximum matching and considers adding or removing one odd component at a time.
For each such choice of vertex-disjoint odd components, it computes a maximum matching on the remaining vertices.
It accepts a change only if it covers more vertices and stops when no such change is possible.
A maximum matching on the remaining vertices rules out (a), while (b) and (c) remove and add one odd component, respectively.
Thus the final packing is maximum by Proposition~\ref{prop01}.
Since $\mcX$ is fixed, each iteration tests polynomially many copies and there are at most $m$ improvements.

\begin{lemma}
\label{lemma18}
Let $G$ be a connected graph of maximum degree $\Delta$, and let $\mcX = \{K_2, F_1, \ldots, F_k\}$ be a fixed finite family of graphs.
Suppose that for each $F_i$, $F_i - v$ has a perfect matching for every $v \in V(F_i)$ with $\deg_{F_i}(v) < \Delta$.
Then a maximum $\mcX$-packing of $G$ can be found in polynomial time.
\end{lemma}
\begin{proof}
Discard each $F_i$ that does not occur as a subgraph of $G$.
If a component of some $F_i$ is $\Delta$-regular, it has no edge to the rest of $G$.
Since $G$ is connected, this copy of $F_i$ covers all vertices and we are done.
Otherwise, every component of each $F_i$ has a vertex of degree less than $\Delta$.
Deleting such a vertex shows that its component has odd order and all other components have even order.
Thus each $F_i$ is connected, has odd order and admits a matching covering all but one vertex.

Let $\nu(G)$ be the number of edges in a maximum matching of $G$.
If a packing $\mcP$ has $t$ odd components, replacing each by a matching missing just one vertex gives $|V(\mcP)| - t \le 2\nu(G)$.
We claim that throughout the algorithm,
\[
|V(\mcP)| = 2\nu(G) + t.
\]
Indeed, we start with a maximum matching.
Since each improvement adds at most one odd component, the bound implies that it must add one and cover exactly one more vertex.

It suffices to show that every non-maximum packing attaining equality admits one of (a)--(c).
We follow the proof of Proposition~\ref{prop01} with the same notation.
For the remaining family $\mcX$, take a counterexample of minimum order among all graphs of maximum degree at most $\Delta$, allowing disconnected graphs.
If a path enters an odd component $F$ from outside at $x$, then $\deg_F(x) < \Delta$, so $F - x$ has a perfect matching.
This suffices for (b) and for the argument excluding the two types of paths in the superposition.

In Case 1, deleting $v,w$ leaves $t$ unchanged and reduces the coverage by two.
The remaining packing therefore gives $\nu(G - \{v,w\}) \ge \nu(G) - 1$ by the above bound.
The reverse inequality follows by adding $vw$ to a maximum matching of $G - \{v,w\}$.
Thus equality holds in the smaller graph as required.

In Case 2, if all vertices of $F - v$ are paired, we again have (c).
Otherwise, at least two vertices of $F - v$ are unpaired.
If one of them, say $x$, has $\deg_F(x) < \Delta$, then $F - x$ has a perfect matching and the same proof applies.

Suppose instead that all unpaired vertices of $F - v$ have degree $\Delta$ in $F$.
Each has all its neighbors in $V(F)$ and is unmatched by $M$, since every edge of $M$ with both endpoints in $V(F)$ is a bridge of $F$.
Any odd component of $\mcP$ meeting $F$ can meet it only at such vertices, since $v$ is uncovered and the paired vertices are matched by $M$.
Since each such component is connected, it lies entirely in $V(F)$.

Switch along all bridges of $F$, remove these odd components of $\mcP$ and add $F$.
This covers $v$ without losing any covered vertex.
Since $\mcP$ already covers $2\nu(G) + t$ vertices, the bound implies that no odd component was removed and exactly one more vertex was covered.
But then all the unpaired vertices of $F$, at least three including $v$, were uncovered by $\mcP$, a contradiction.
This proves the lemma.
\end{proof}

\end{document}